\documentclass[12pt,english]{extarticle}

\usepackage[T1]{fontenc}
\usepackage[utf8]{inputenc}
\usepackage{babel}
\usepackage{mathptmx}

\usepackage{geometry}
\usepackage{amsmath,amssymb,amsfonts,amsthm}
\usepackage{mathrsfs}
\usepackage{nicefrac}

\usepackage{graphicx}
\usepackage{float}
\usepackage{multirow}
\usepackage{booktabs}
\usepackage{array}
\usepackage{subcaption}

\usepackage{tikz}
\usetikzlibrary{
    shapes,
    arrows.meta,
    positioning,
    calc,
    quotes
}

\usepackage{xcolor}
\usepackage{textcomp}
\usepackage{manyfoot}
\usepackage[title]{appendix}
\usepackage{listings}

\usepackage{hyperref}

\newtheorem{theorem}{Theorem}
\newtheorem{lemma}[theorem]{Lemma}

\theoremstyle{definition}
\newtheorem{example}[theorem]{Example}
\newtheorem{definition}[theorem]{Definition}
\newtheorem{proposition}[theorem]{Proposition}
\newtheorem{corollary}[theorem]{Corollary}
\theoremstyle{remark}
\newtheorem{remark}[theorem]{Remark}

\begin{document}

\title{
Char-\texorpdfstring{$m$}{m} Networks and the Inverse Function Method for Network Coding
}

\author{
Victor Pe\~na-Macias\\
\and
Ross Mary Saenz Lesmes\\
}

\date{}

\maketitle

\begin{abstract}
The Char-$m$ networks ($m\geq2$) and the non-Char-$(m+1)$
networks ($m\geq1$) are two families of networks whose linear
coding capacities depend on the characteristic of the underlying
finite field.
The inverse function method is a technique for deriving
characteristic-dependent linear rank inequalities by using
the topology of a network to guide the construction of
linear maps and subspaces. In this paper, we develop a unified construction of the
auxiliary subspace required by the method, yielding a general inequality for subspace ranks whose validity
is completely characterized in terms of the field characteristic
and the parameters of the construction. The inequalities
associated with the Char-$m$ and non-Char-$(m+1)$ networks
are obtained as particular instances. We also determine the minimum ambient dimension admitting
a counterexample in each excluded characteristic,
establish implications among these inequalities and
non-implication results involving the Fano-network inequality
under specified classes of variable substitutions, and investigate their consequences for
the linear coding capacities of the associated networks.
\end{abstract}


\medskip


\section{Introduction}

Network coding was introduced by Ahlswede et al. in 2000 \cite{ref1}. It studies directed graphs, or networks, in which source messages are encoded and transmitted so that receivers can recover the messages they request. The central problem is to find efficient codes satisfying these demands. The efficiency of a code is measured by its rate, and the supremum of achievable rates is the coding capacity. Restrictions on the encoding and decoding operations lead to different notions of capacity, including linear and routing capacity \cite{ref3,ref9}.

Using entropy and information inequalities, information theory provides powerful tools for determining bounds on coding capacities \cite{ref7,ref8}. Information inequalities are closely related to inequalities from linear algebra known as linear rank inequalities \cite{ref10,ref14,ref16,ref23}. Linear rank inequalities involve dimensions of sums of subspaces of a finite-dimensional vector space. Every information inequality induces a linear rank inequality, but the converse does not hold. A classical example of a linear rank inequality that is not an information inequality is Ingleton's inequality \cite{ref14}. Several concepts from linear algebra have counterparts in information theory: the dimension of a subspace corresponds to entropy, suitable codimensions correspond to conditional entropy, and dimensions of intersections play the role of mutual information. Consequently, linear rank inequalities are useful for analyzing the coding capacity of networks with vector-space-structured codes \cite{ref3,ref7,ref9}. Beyond network coding, information inequalities and linear rank inequalities have also played an important role in other areas, particularly in secret sharing \cite{ref12,ref15,ref17,ref18,ref21}.

Some inequalities involving the dimensions of vector subspaces are valid only over fields of specified characteristics; these are known as characteristic-dependent linear rank inequalities. They have the same algebraic form as ordinary linear rank inequalities, but their validity depends on the characteristic of the underlying field. When restricted to finite fields, this characteristic dependence makes them particularly useful for studying linear coding problems whose behavior changes with the field characteristic \cite{ref2,ref11,ref15,ref21}. Several methods are known for generating such inequalities \cite{ref2,ref6,ref11,ref13,ref21,ref20}. Our focus is on the inverse function method proposed by Dougherty, Freiling, and Zeger in \cite{ref11}, which is closely related to linear network coding. Other approaches are based on studying the behavior of certain binary matrices \cite{ref19}, complementary vector spaces \cite{ref2,ref20}, or access structures associated with representable matroids \cite{ref21}.

The inverse function method uses the topology of a network to guide the construction and combination of linear maps, using lemmas that guarantee the existence of suitable maps and subspaces. A crucial step in the method is the construction of an auxiliary subspace \(S\) that becomes trivial under an appropriate characteristic assumption. Once such a subspace is obtained, the resulting codimension estimates lead to a characteristic-dependent linear rank inequality. However, no general procedure is known for constructing \(S\) from the network topology. Networks used in the inverse function method often exhibit characteristic-dependent linear coding behavior. For example, the Fano network has linear coding capacity one over fields of characteristic \(2\), but only \(\nicefrac{4}{5}\) over fields of other characteristics, and it gives rise to an inequality valid over finite fields of characteristic different from \(2\). Conversely, the non-Fano network has linear coding capacity one over fields of characteristic different from \(2\), but only \(\nicefrac{5}{6}\) over fields of characteristic \(2\), and it gives rise to an inequality valid over finite fields of characteristic \(2\) \cite{ref7}. This suggests that a suitable subspace \(S\) may be obtainable when the network exhibits characteristic-dependent coding behavior. In several constructions based on the inverse function method, the network topology is specifically designed so that the linear dependencies required to construct such a subspace can be enforced. Consequently, these networks often involve a relatively large number of vertices and edges and may exhibit intricate topologies; see, for example, \cite{ref6,ref13}. It remains an open question how broadly the method can be applied to networks with more general characteristic-dependent dependency patterns.

The Char-\(m\) networks were introduced by Connelly and Zeger in \cite{ref5}, with one network for each \(m\geq2\), and they provide a natural family in which to investigate this question. Their linear coding capacity is one when the field characteristic divides \(m\), and is strictly less than one otherwise. Reference \cite{ref4} introduced a second family, which we call the non-Char-\((m+1)\) networks, with one network for each \(m\geq1\). For \(m\geq2\), the non-Char-\((m+1)\) network is obtained from the corresponding Char-\(m\) network by adding one edge. These networks have linear coding capacity one when the field characteristic does not divide \(m+1\). When the characteristic divides \(m+1\), their linear coding capacity is strictly less than one. The case \(m=1\) is exceptional: after an appropriate relabeling of its nodes, the non-Char-\(2\) network coincides with the classical non-Fano network. We emphasize that the Fano network is not a member of the Char-\(m\) family considered here.

In \cite{ref22}, a preliminary application of the inverse
function method to the Char-\(2\) network was presented.
Our construction of \(S\) differs substantially from that
in \cite{ref22} and ensures the injectivity conditions required
to prove that \(S\) is trivial under the corresponding
characteristic hypothesis. More generally, we develop a unified construction
of $S$ parameterized by the set of intermediate nodes connected
to the additional receiver demanding $A_1$. This yields a
general inequality for which we establish necessary
and sufficient conditions on the field characteristic for
validity over all subspace arrangements of arbitrary finite
dimension. The inequalities associated with the Char-$m$
networks, for $m\geq2$, and the non-Char-$(m+1)$ networks, for
$m\geq1$, follow as particular instances. The former involve
$2m+4$ variables and are valid over fields of characteristic
zero or of positive characteristic not dividing $m$; the
latter involve $2m+5$ variables and are valid over fields
whose characteristic divides $m+1$. Together, the two
families yield a characteristic-dependent linear rank inequality
involving exactly $N$ variables for every integer $N\geq7$.

We investigate the relationships among the inequalities obtained
in this work and their connections with previously known
characteristic-dependent linear rank inequalities. In particular,
we establish non-implication results concerning the Char-\(2\)-network
inequality and the Fano-network inequality obtained in \cite{ref11},
combining theoretical arguments with exhaustive computational
verification over a specified class of variable substitutions.
We also establish a general implication between the
Char-$m$-network and non-Char-$(m+1)$-network inequalities
for $m\geq2$ under suitable subspace containment conditions.
Furthermore, we determine the minimum ambient dimension
admitting a counterexample to the general inequality in
each excluded characteristic.

We construct an explicit \((m+2,m+3)\)-linear code, valid
over any finite field, for both the Char-\(m\) and
non-Char-\((m+1)\) network families. This construction provides
a lower bound of \(\frac{m+2}{m+3}\) on their linear
coding capacities, including the characteristic regimes in
which the networks are not scalar-linearly solvable. Furthermore, we determine the routing capacities of the networks
in both families and show that the rate achieved by our code
strictly exceeds the routing capacity of each corresponding network.

The paper is organized as follows. Sections 2 and 3 introduce
the necessary linear-algebraic and network coding concepts.
Section 4 describes the two network families, while Section 5
develops the unified inverse function construction.
Section 6 examines relationships among the resulting inequalities,
and Section 7 studies their consequences for linear coding and
routing capacities.

\section{Inequalities in linear algebra}

We begin by introducing the linear-algebraic language in which the
main results will be formulated. In particular, we use entropy notation
for dimensions and codimensions of subspaces, which will later allow
the constraints imposed by a network to be expressed directly as linear
rank inequalities.

Let $A$, $B$ be vector subspaces of a finite-dimensional vector
space $V$ over a field $\mathbb{F}$. As is customary, we
use terminology from information theory to describe concepts arising
from linear algebra \cite{ref23}. The entropy of
$A$ is its dimension, i.e., $\mathrm{H}\left(A\right):=\dim\left(A\right)$.
The joint entropy of $A$ and $B$ is $\mathrm{H}\left(A,B\right):=\dim\left(A+B\right)$,
where $A+B$ denotes the sum of $A$ and $B$. In general, let $\sum_{i\in I}A_i$
denote the sum of the subspaces $A_i$, where $i\in I:=\left\{ 1,\ldots,n\right\} $.
Then the joint entropy of $A_{1}$, $\ldots$, $A_{n}$ is
$\mathrm{H}\left(A_{i}:i\in I\right):=\dim\left(\underset{i\in I}{\sum}A_{i}\right)$. Other measures are given as follows. The mutual information of $A$
and $B$ is given by $\mathrm{I}\left(A;B\right):=\dim\left(A\cap B\right)$. The \emph{codimension} of $A$ in $V$ is given by
$
\text{codim}_{V}\left(A\right):=\dim\left(V\right)-\dim\left(A\right)
$. Then, the conditional entropy of $A$ given $B$ is
$\mathrm{H}\left(A\mid B\right):=\text{codim}_{A}\left(A\cap B\right)$, and the conditional mutual information of $A$ and $B$ given a subspace
$C$ is $\mathrm{I}\left(A;B\mid C\right):=\text{codim}_{A}\left(A\cap C\right)-\text{codim}_{A}\left(A\cap\left(B+C\right)\right)$.

\begin{definition}
Let $P$ be a nonempty proper subset of
$\{0\}\cup\mathbb{P}$, where $\mathbb{P}$ denotes the set
of prime numbers. Let $S_{1}$, $\ldots$,
$S_{q}$ be subsets of $\left\{1,\ldots,r\right\}$. Let $\alpha_i\in\mathbb{R}$
for $1\leq i\leq q$. An inequality of the form $\sum_{i=1}^{q} \alpha_i\, \mathrm{H}\left(A_j:j\in S_i\right)\geq 0$ is called a \emph{characteristic-dependent linear rank inequality}
if it holds for all subspaces $A_{1}$, $\ldots$, $A_{r}$ of a common finite-dimensional vector space  over fields of characteristic in $P$, but fails for some subspace arrangement over a field of
each characteristic outside $P$.
\end{definition}
An inequality of the same form is called a linear rank inequality
if it holds over fields of every characteristic. It is called an
information inequality if the expression holds for the entropies of
all jointly distributed random variables in place of the subspaces.
Every information inequality is also a linear rank inequality,
but the converse does not hold \cite{ref14,ref16}.

\begin{example}
\label{exa:primer ejemplo}

We recall several inequalities that will be used for comparison. The
following two are Shannon-type information inequalities:
\begin{equation}
\label{eq:example2-monotonicity}
\mathrm{H}(A_{1})
\leq
\mathrm{H}(A_{1},A_{2}),\qquad \mathrm{H}(A_{1},A_{2})
\leq
\mathrm{H}(A_{1})+\mathrm{H}(A_{2}).
\end{equation}
The well-known Ingleton inequality \cite{ref14}, which is a linear
rank inequality but not an information inequality, is
\begin{equation}
\label{eq:example2-ingleton}
\mathrm{I}(A_{1};A_{2})
\leq
\mathrm{I}(A_{1};A_{2}\mid A_{3})
+
\mathrm{I}(A_{1};A_{2}\mid A_{4})
+
\mathrm{I}(A_{3};A_{4}).
\end{equation}
We also recall the following two characteristic-dependent linear rank
inequalities from \cite{ref11}. Over fields of characteristic different from $2$, the
Fano-network inequality is
\begin{equation}
\label{eq:fano-inequality}
\begin{aligned}
2\mathrm{H}(A_{1})
+\mathrm{H}(A_{2})
+2\mathrm{H}(A_{3})
\leq{}&
\mathrm{H}(A_{4})
+\mathrm{H}(A_{5})
+\mathrm{H}(A_{6})
+\mathrm{H}(A_{7})+2\mathrm{H}(A_{1}\mid A_{4},A_{7})\\
&+\mathrm{H}(A_{2}\mid A_{5},A_{7})+2\mathrm{H}(A_{3}\mid A_{1},A_{5})
+3\mathrm{H}(A_{5}\mid A_{4},A_{6}) \\
&+3\mathrm{H}(A_{7}\mid A_{3},A_{6})
+5\mathrm{H}(A_{6}\mid A_{1},A_{2})
+5\mathrm{H}(A_{4}\mid A_{2},A_{3}) \\
&+5\Bigl[
\mathrm{H}(A_{1})
+\mathrm{H}(A_{2})
+\mathrm{H}(A_{3})
-\mathrm{H}(A_{1},A_{2},A_{3})
\Bigr].
\end{aligned}
\end{equation}
Over fields of characteristic $2$, the non-Fano-network
inequality is
\begin{equation}
\label{eq:nonfano-inequality}
\begin{aligned}
2\mathrm{H}(A_{1})
+3\mathrm{H}(A_{2})
+2\mathrm{H}(A_{3})
\leq{}&
\mathrm{H}(A_{4})
+\mathrm{H}(A_{5})
+\mathrm{H}(A_{6})
+3\mathrm{H}(A_{7}) +2\mathrm{H}(A_{1}\mid A_{4},A_{7})\\
&+3\mathrm{H}(A_{2}\mid A_{5},A_{7})+2\mathrm{H}(A_{3}\mid A_{6},A_{7})
+2\mathrm{H}(A_{6}\mid A_{1},A_{2}) \\
&+4\mathrm{H}(A_{5}\mid A_{1},A_{3})
+3\mathrm{H}(A_{4}\mid A_{2},A_{3}) \\
&+6\mathrm{H}(A_{7}\mid A_{1},A_{2},A_{3})
+\mathrm{H}(A_{3}\mid A_{4},A_{5},A_{6}) \\
&+7\Bigl[
\mathrm{H}(A_{1})
+\mathrm{H}(A_{2})
+\mathrm{H}(A_{3})
-\mathrm{H}(A_{1},A_{2},A_{3})
\Bigr].
\end{aligned}
\end{equation}

\end{example}

\section{Network coding}

The linear rank inequalities introduced above become relevant to network
coding because the constraints imposed by a linear network code can
be expressed as relations among subspaces. We now recall the basic
concepts of network coding needed to make this connection precise,
omitting some formal details for the sake of exposition.

A network is a connected directed acyclic graph. Each edge has an initial node and a terminal node.
Parallel edges are not allowed. Certain nodes are designated as sources
and others as receivers. A source node is incident only to edges for
which it is the initial node, whereas a receiver node is incident
only to edges for which it is the terminal node. A message is a $k$-tuple
of elements from a finite set called the alphabet. Each source holds
a message that is requested by a receiver. A node that is neither
a source nor a receiver is called an intermediate node.

Every node that is not a source can store a message consisting of
an \(n\)-tuple of elements from the alphabet. The message available at
such a node depends on, or is a combination of, the messages transmitted
through the edges whose terminal node is that node. In other words,
the messages available at intermediate nodes and receivers are functions
of the messages available at other intermediate nodes and at the sources.
In this node-based formulation, all outgoing edges of a node carry
its assigned message.
The network coding problem consists of finding efficient message assignments,
or encoding functions, that allow the receivers to recover the messages
they request. Such a message assignment is a \((k,n)\)-code of rate \(\nicefrac{k}{n}\). Since
larger rates are desirable, the capacity of a network is defined as
the supremum of the rates achievable by all possible codes
\cite{ref1,ref3,ref7}. In the networks considered below, the network
structure implies that every \((k,n)\)-code satisfies
$\nicefrac{k}{n}\leq1$. Thus, whenever a \((1,1)\)-code exists, the corresponding coding
capacity is \(1\). A network is called solvable over a given alphabet if it
admits a \((1,1)\)-code over that alphabet. It is called
scalar-linearly solvable over a finite field if it admits
a \((1,1)\)-linear code over that field.

For linear codes over a finite field, the network coding problem
can be formulated in terms of subspaces. The messages are
replaced by subspaces of a finite-dimensional vector space $V$, and
each receiver requests one of these subspaces. The problem then consists
of finding a tuple of subspaces satisfying the following conditions:
\begin{itemize}
\item \textbf{Messages:} Each source is associated with a subspace of dimension
$k$, and these subspaces are mutually independent. That is, no nonzero
vector in one source subspace can be expressed as a linear combination
of vectors belonging to the sum of the subspaces associated with the
other sources.
\item \textbf{Encoding:} Each non-source node is associated with a subspace
of dimension at most $n$. This subspace is contained in the sum of
the subspaces associated with the initial nodes of all edges whose
terminal node is the given node.
\item \textbf{Decoding:} The subspace associated with each receiver contains the requested source subspace.
\end{itemize}
A tuple of subspaces satisfying these conditions is called a $\left(k,n\right)$-linear
code, or simply a linear solution. As before, efficient rates are
sought, and the supremum of all achievable rates is called the linear
coding capacity of the network.

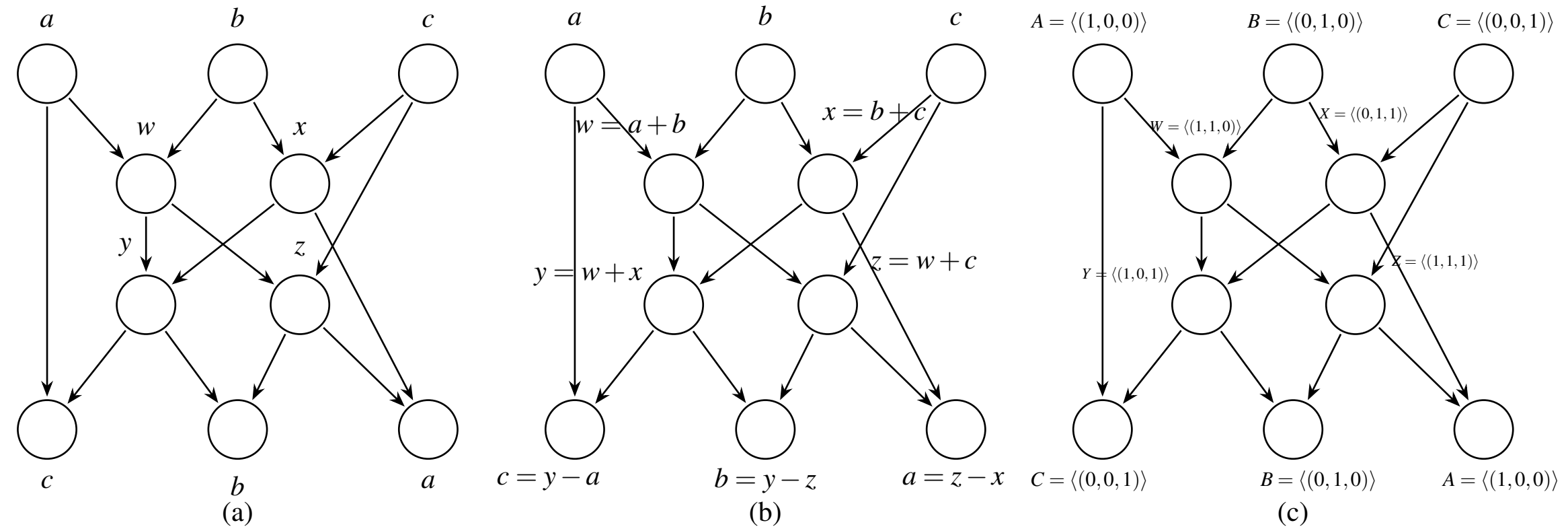
\begin{figure}[ht]
\centering

\resizebox{0.98\textwidth}{!}{%
\begin{tikzpicture}[
    >=Stealth,
    vertex/.style={
        circle,
        draw,
        minimum size=8mm,
        inner sep=0pt,
        line width=0.7pt
    },
    edge/.style={
        ->,
        line width=0.7pt,
        shorten >=1pt,
        shorten <=1pt
    },
    every node/.style={
        font=\small
    }
]


\begin{scope}[xshift=0cm]

\node[vertex] (a1) at (0,5.4) {};
\node[vertex] (b1) at (2.6,5.4) {};
\node[vertex] (c1) at (5.2,5.4) {};

\node[vertex] (w1) at (1.35,3.9) {};
\node[vertex] (x1) at (3.45,3.9) {};

\node[vertex] (y1) at (1.35,2.25) {};
\node[vertex] (z1) at (3.45,2.25) {};

\node[vertex] (cb1) at (0,0.55) {};
\node[vertex] (bb1) at (2.6,0.55) {};
\node[vertex] (ab1) at (5.2,0.55) {};

\node[above=2pt] at (a1.north) {$a$};
\node[above=2pt] at (b1.north) {$b$};
\node[above=2pt] at (c1.north) {$c$};

\node[above=3pt] at (w1.north) {$w$};
\node[above=3pt] at (x1.north) {$x$};

\node[above=3pt, xshift=-8pt] at (y1.north) {$y$};
\node[above=3pt] at (z1.north) {$z$};

\node[below=2pt] at (cb1.south) {$c$};
\node[below=2pt] at (bb1.south) {$b$};
\node[below=2pt] at (ab1.south) {$a$};

\draw[edge] (a1) -- (w1);
\draw[edge] (b1) -- (w1);

\draw[edge] (b1) -- (x1);
\draw[edge] (c1) -- (x1);

\draw[edge] (w1) -- (y1);
\draw[edge] (x1) -- (y1);

\draw[edge] (w1) -- (z1);
\draw[edge] (c1) -- (z1);

\draw[edge] (a1) -- (cb1);

\draw[edge] (y1) -- (cb1);
\draw[edge] (y1) -- (bb1);

\draw[edge] (z1) -- (bb1);
\draw[edge] (z1) -- (ab1);

\draw[edge] (x1) -- (ab1);

\node at (2.6,-0.60) {(a)};

\end{scope}


\begin{scope}[xshift=7.2cm]

\node[vertex] (a2) at (0,5.4) {};
\node[vertex] (b2) at (2.6,5.4) {};
\node[vertex] (c2) at (5.2,5.4) {};

\node[vertex] (w2) at (1.35,3.9) {};
\node[vertex] (x2) at (3.45,3.9) {};

\node[vertex] (y2) at (1.35,2.25) {};
\node[vertex] (z2) at (3.45,2.25) {};

\node[vertex] (c2b) at (0,0.55) {};
\node[vertex] (b2b) at (2.6,0.55) {};
\node[vertex] (a2b) at (5.2,0.55) {};

\node[above=3pt] at (a2.north) {$a$};
\node[above=3pt] at (b2.north) {$b$};
\node[above=3pt] at (c2.north) {$c$};

\node[
    anchor=south east,
    xshift=9pt,
    yshift=3pt
] at (w2.north)
{$w=a+b$};

\node[
    anchor=south west,
    xshift=-6pt,
    yshift=8pt
] at (x2.north)
{$x=b+c$};

\node[
    anchor=east,
    xshift=-8pt
] at (y2.north)
{$y=w+x$};

\node[
    anchor=west,
    xshift=7pt,
    yshift=5pt
] at (z2.north)
{$~~z=w+c$};

\node[
    anchor=north east,
    xshift=14pt,
    yshift=1pt
] at (c2b.south)
{$c=y-a$};

\node[
    anchor=north,
    yshift=1pt
] at (b2b.south)
{$b=y-z$};

\node[
    anchor=north west,
    xshift=-25pt,
    yshift=1pt
] at (a2b.south)
{$a=z-x$};

\draw[edge] (a2) -- (w2);
\draw[edge] (b2) -- (w2);

\draw[edge] (b2) -- (x2);
\draw[edge] (c2) -- (x2);

\draw[edge] (w2) -- (y2);
\draw[edge] (x2) -- (y2);

\draw[edge] (w2) -- (z2);
\draw[edge] (c2) -- (z2);

\draw[edge] (a2) -- (c2b);

\draw[edge] (y2) -- (c2b);
\draw[edge] (y2) -- (b2b);

\draw[edge] (z2) -- (b2b);
\draw[edge] (z2) -- (a2b);

\draw[edge] (x2) -- (a2b);

\node at (2.6,-0.60) {(b)};

\end{scope}


\begin{scope}[xshift=14.4cm]

\node[vertex] (A3) at (0,5.4) {};
\node[vertex] (B3) at (2.6,5.4) {};
\node[vertex] (C3) at (5.2,5.4) {};

\node[vertex] (W3) at (1.35,3.9) {};
\node[vertex] (X3) at (3.45,3.9) {};

\node[vertex] (Y3) at (1.35,2.25) {};
\node[vertex] (Z3) at (3.45,2.25) {};

\node[vertex] (C3b) at (0,0.55) {};
\node[vertex] (B3b) at (2.6,0.55) {};
\node[vertex] (A3b) at (5.2,0.55) {};


\node[
    anchor=south east,
    xshift=22pt,
    font=\scriptsize
] at (A3.north)
{$A=\langle(1,0,0)\rangle$};

\node[
    anchor=south,
    xshift=5pt,
    font=\scriptsize
] at (B3.north)
{$B=\langle(0,1,0)\rangle$};

\node[
    anchor=south west,
    xshift=-22pt,
    font=\scriptsize
] at (C3.north)
{$C=\langle(0,0,1)\rangle$};


\node[
    anchor=south east,
    xshift=20pt,
    yshift=3pt,
    font=\tiny
] at (W3.north)
{$W=\langle(1,1,0)\rangle$};

\node[
    anchor=south west,
    xshift=-18pt,
    yshift=8pt,
    font=\tiny
] at (X3.north)
{$X=\langle(0,1,1)\rangle$};


\node[
    anchor=east,
    xshift=-8pt,
    font=\tiny
] at (Y3.north)
{$Y=\langle(1,0,1)\rangle$};

\node[
    anchor=west,
    xshift=7pt,
    yshift=5pt,
    font=\tiny
] at (Z3.north)
{$~~Z=\langle(1,1,1)\rangle$};


\node[
    anchor=north east,
    xshift=22pt,
    font=\scriptsize
] at (C3b.south)
{$C=\langle(0,0,1)\rangle$};

\node[
    anchor=north,
    xshift=10pt,
    font=\scriptsize
] at (B3b.south)
{$B=\langle(0,1,0)\rangle$};

\node[
    anchor=north west,
    xshift=-20pt,
    font=\scriptsize
] at (A3b.south)
{$A=\langle(1,0,0)\rangle$};


\draw[edge] (A3) -- (W3);
\draw[edge] (B3) -- (W3);

\draw[edge] (B3) -- (X3);
\draw[edge] (C3) -- (X3);


\draw[edge] (W3) -- (Y3);
\draw[edge] (X3) -- (Y3);

\draw[edge] (W3) -- (Z3);
\draw[edge] (C3) -- (Z3);


\draw[edge] (A3) -- (C3b);

\draw[edge] (Y3) -- (C3b);
\draw[edge] (Y3) -- (B3b);

\draw[edge] (Z3) -- (B3b);
\draw[edge] (Z3) -- (A3b);

\draw[edge] (X3) -- (A3b);

\node at (2.6,-0.60) {(c)};

\end{scope}

\end{tikzpicture}%
}

\caption{Left: Fano network. Center: A linear solution over a finite field $\mathbb{F}$
of characteristic $2$. Right: The same solution represented in terms of subspaces of $\mathbb{F}^{3}$.}
\label{fig:Left:-Fano-network}

\end{figure}

Figure \ref{fig:Left:-Fano-network} (left) shows a solvable
network known as the Fano network \cite{ref9}. We use this
example to illustrate linear network codes and the role of
linear rank inequalities in deriving bounds on coding capacity.
The code shown in the center works only over finite fields of characteristic
$2$. The code on the right is expressed in terms of subspaces
and constitutes a $\left(1,1\right)$-linear code over finite fields
of characteristic $2$. In this representation, the subspace $W$
is generated by $w=\left(1,1,0\right)=a+b$, where $a=\left(1,0,0\right)$
and $b=\left(0,1,0\right)$. The subspace $X$ is generated by $x=\left(0,1,1\right)=b+c$,
where $c=\left(0,0,1\right)$. The subspace $Y$ is generated by $y=\left(1,0,1\right)=w+x$.
The subspace $Z$ is generated by $z=\left(1,1,1\right)=w+c$. The
subspace $C$ is generated by $c$, where $c=a+y$. Similarly, the
subspace $B$ is generated by $b$, where $b=y+z$, and the subspace
$A$ is generated by $a$, where $a=z+x$.

\begin{figure}[ht]
\centering

\begin{minipage}{0.98\textwidth}
\centering


\resizebox{\textwidth}{!}{%
\begin{tikzpicture}[
    >=Stealth,
    vertex/.style={
        circle,
        draw,
        minimum size=8mm,
        inner sep=0pt,
        line width=0.7pt
    },
    edge/.style={
        ->,
        line width=0.7pt,
        shorten >=1pt,
        shorten <=1pt
    },
    every node/.style={
        font=\small
    },
    toptext/.style={
        font=\scriptsize
    }
]


\begin{scope}[xshift=0cm]

\node[vertex] (aT) at (0,5.4) {};
\node[vertex] (bT) at (2.6,5.4) {};
\node[vertex] (cT) at (5.2,5.4) {};

\node[vertex] (w) at (1.35,3.9) {};
\node[vertex] (x) at (3.45,3.9) {};

\node[vertex] (y) at (1.35,2.25) {};
\node[vertex] (z) at (3.45,2.25) {};

\node[vertex] (cB) at (0,0.55) {};
\node[vertex] (bB) at (2.6,0.55) {};
\node[vertex] (aB) at (5.2,0.55) {};


\node[toptext, anchor=south] at (aT.north)
{$a=(a_1,a_2,a_3,a_4)$};

\node[toptext, anchor=south] at (bT.north)
{$~~b=(b_5,b_6,b_7,b_8)$};

\node[toptext, anchor=south] at (cT.north)
{$~~~~~~c=(c_9,c_{10},c_{11},c_{12})$};

\node[above=3pt] at (w.north) {$w$};
\node[above=3pt] at (x.north) {$x$};

\node[above=3pt, xshift=-8pt] at (y.north) {$y$};
\node[above=3pt] at (z.north) {$z$};

\node[below=2pt] at (cB.south) {$c$};
\node[below=2pt] at (bB.south) {$b$};
\node[below=2pt] at (aB.south) {$a$};


\draw[edge] (aT) -- (w);
\draw[edge] (bT) -- (w);

\draw[edge] (bT) -- (x);
\draw[edge] (cT) -- (x);

\draw[edge] (w) -- (y);
\draw[edge] (x) -- (y);

\draw[edge] (w) -- (z);
\draw[edge] (cT) -- (z);

\draw[edge] (aT) -- (cB);

\draw[edge] (y) -- (cB);
\draw[edge] (y) -- (bB);

\draw[edge] (z) -- (bB);
\draw[edge] (z) -- (aB);

\draw[edge] (x) -- (aB);

\end{scope}


\begin{scope}[xshift=11cm]

\node[vertex] (AT) at (0,5.4) {};
\node[vertex] (BT) at (2.6,5.4) {};
\node[vertex] (CT) at (5.2,5.4) {};

\node[vertex] (W) at (1.35,3.9) {};
\node[vertex] (X) at (3.45,3.9) {};

\node[vertex] (Y) at (1.35,2.25) {};
\node[vertex] (Z) at (3.45,2.25) {};

\node[vertex] (CB) at (0,0.55) {};
\node[vertex] (BB) at (2.6,0.55) {};
\node[vertex] (AB) at (5.2,0.55) {};


\node[
    toptext,
    anchor=south east,
    xshift=15pt
] at (AT.north)
{$A=\langle e_1,e_2,e_3,e_4\rangle$};

\node[
    toptext,
    anchor=south,
    xshift=3pt
] at (BT.north)
{$B=\langle e_5,e_6,e_7,e_8\rangle$};

\node[
    toptext,
    anchor=south west,
    xshift=-18pt
] at (CT.north)
{$C=\langle e_9,e_{10},e_{11},e_{12}\rangle$};

\node[above=3pt] at (W.north) {$W$};
\node[above=3pt] at (X.north) {$X$};

\node[above=3pt, xshift=-8pt] at (Y.north) {$Y$};
\node[above=3pt] at (Z.north) {$Z$};

\node[below=2pt] at (CB.south) {$C$};
\node[below=2pt] at (BB.south) {$B$};
\node[below=2pt] at (AB.south) {$A$};


\draw[edge] (AT) -- (W);
\draw[edge] (BT) -- (W);

\draw[edge] (BT) -- (X);
\draw[edge] (CT) -- (X);

\draw[edge] (W) -- (Y);
\draw[edge] (X) -- (Y);

\draw[edge] (W) -- (Z);
\draw[edge] (CT) -- (Z);

\draw[edge] (AT) -- (CB);

\draw[edge] (Y) -- (CB);
\draw[edge] (Y) -- (BB);

\draw[edge] (Z) -- (BB);
\draw[edge] (Z) -- (AB);

\draw[edge] (X) -- (AB);

\end{scope}

\end{tikzpicture}%
}

\vspace{-5mm}


\noindent
\begin{minipage}[t]{0.48\linewidth}
\centering

{\footnotesize
\[
\begin{aligned}
w &=
(a_1+b_5,\,
 a_2+b_6,\,
 a_3+b_7,\\
&\qquad
 a_4+b_8,\,
 b_5+b_8),
\\[1mm]
x &=
(c_9-b_5,\,
 c_{10}-b_6,\,
 c_{11}+b_7,\\
&\qquad
 c_{12}+b_8,\,
 b_6),
\\[1mm]
y &=
(c_9+a_1,\,
 c_{10}+a_2,\,
 c_{11}-a_3,\\
&\qquad
 c_{12}-a_4,\,
 a_3+b_7),
\\[1mm]
z &=
(a_1+b_5+c_9,\,
 a_2+b_6+c_{10},\\
&\qquad
 a_3+b_7+c_{11},\,
 a_4+b_8+c_{12},\\
&\qquad
 b_5+b_8+c_{12}).
\end{aligned}
\]
}

\vspace{-1mm}
{\small (a)}

\end{minipage}
\hfill
\begin{minipage}[t]{0.48\linewidth}
\centering

{\footnotesize
\[
\begin{aligned}
W &=
\bigl\langle
e_1+e_5,\,
e_2+e_6,\,
e_3+e_7,
\\
&\qquad
e_4+e_8,\,
e_5+e_8
\bigr\rangle,
\\[1mm]
X &=
\bigl\langle
e_9-e_5,\,
e_{10}-e_6,\,
e_{11}+e_7,
\\
&\qquad
e_{12}+e_8,\,
e_6
\bigr\rangle,
\\[1mm]
Y &=
\bigl\langle
e_9+e_1,\,
e_{10}+e_2,\,
e_{11}-e_3,
\\
&\qquad
e_{12}-e_4,\,
e_3+e_7
\bigr\rangle,
\\[1mm]
Z &=
\bigl\langle
e_1+e_5+e_9,\,
e_2+e_6+e_{10},
\\
&\qquad
e_3+e_7+e_{11},\,
e_4+e_8+e_{12},
\\
&\qquad
e_5+e_8+e_{12}
\bigr\rangle.
\end{aligned}
\]
}

\vspace{-1mm}
{\small (b)}

\end{minipage}

\end{minipage}

\caption{(a) A $(4,5)$-linear code of the Fano network. (b) The same solution represented in terms of vector subspaces, where $e_{i}$ denotes the $i$-th canonical basis vector of $\mathbb{F}^{12}$.}
\label{fig:Left:-Fano-network-fraccional sol}

\end{figure}

Information inequalities show that the Fano network has capacity
at most $1$ \cite{ref9}. The preceding code attains this bound
over fields of characteristic $2$. Using the Fano-network inequality \eqref{eq:fano-inequality}, we can show that
the linear capacity over finite fields of characteristic different
from $2$ is at most $\nicefrac{4}{5}$, as follows. Suppose that
$\mathrm{H}\left(A\right)=\mathrm{H}\left(B\right)=\mathrm{H}\left(C\right)=k$,
$\mathrm{H}\left(A,B,C\right)=3k$, and $\mathrm{H}\left(W\right),\mathrm{H}\left(X\right),\mathrm{H}\left(Y\right),\mathrm{H}\left(Z\right)\leq n$.
Moreover, the network constraints imply $W\leq A+B$,  $X\leq B+C$,
$Y\leq W+X$,   $Z\leq W+C$,  $C\leq A+Y$,   $B\leq Y+Z$,  $A\leq Z+X$.
Setting
\begin{equation}
\label{eq:fano-variable-identification}
A_1=A,\qquad A_2=B,\qquad A_3=C,\qquad
A_4=X,\qquad A_5=Y,\qquad A_6=W,\qquad A_7=Z,
\end{equation}
all conditional entropies in \eqref{eq:fano-inequality} vanish,
as does the source-dependence term. Therefore,
\[
2\mathrm{H}\left(A\right)+\mathrm{H}\left(B\right)+2\mathrm{H}\left(C\right)\leq\mathrm{H}\left(W\right)+\mathrm{H}\left(X\right)+\mathrm{H}\left(Y\right)+\mathrm{H}\left(Z\right).
\]
Using the assumptions above, we obtain $5k\leq4n$, and hence $\nicefrac{k}{n}\leq\nicefrac{4}{5}$.
Thus, the linear capacity of the Fano network over finite fields of
characteristic different from $2$  is at most $\nicefrac{4}{5}$.
Figure \ref{fig:Left:-Fano-network-fraccional sol} shows, on the
left, a $\left(4,5\right)$-linear solution and, on the right, the
same solution represented in terms of subspaces. This solution
is valid over finite fields of arbitrary characteristic. Therefore,
the linear capacity of the Fano network over finite fields of characteristic
different from $2$ is exactly $\nicefrac{4}{5}$. The solution presented
here was originally given in \cite{ref9},
up to a relabeling of the variables; we express it in terms of subspaces.

\section{
Char-\texorpdfstring{$m$}{m} and
Non-Char-\texorpdfstring{$(m+1)$}{(m+1)} networks
}

We now turn to the two families of networks that play a central role
in this paper. Their characteristic-dependent coding behavior makes
them natural candidates for the application of the inverse function
method and the construction of characteristic-dependent linear rank
inequalities. Using the notation introduced in this work, we describe
their structure and examine their linear coding behavior over fields
of different characteristics.
\begin{figure}[ht]
\centering

\begin{subfigure}[t]{0.49\textwidth}
\centering
\resizebox{\linewidth}{!}{%
\begin{tikzpicture}[
    x=0.95cm,
    y=0.95cm,
    >=latex,
    vertex/.style={
        circle,
        draw,
        minimum size=8mm,
        inner sep=0pt,
        line width=0.7pt
    },
    edge/.style={
        ->,
        line width=0.7pt
    },
    nlabel/.style={
        font=\Large
    },
    dots/.style={
        font=\Large
    }
]

\node[vertex] (A1t) at (0,8.0) {};
\node[nlabel] at (0,8.75) {$A_1$};
\node[vertex] (A2t) at (3.3,8.0) {};
\node[nlabel] at (3.3,8.75) {$A_2$};
\node[dots] at (6.2,8.55) {$\cdots$};
\node[dots] at (6.2,7.95) {$\cdots$};
\node[vertex] (Amt) at (9.7,8.0) {};
\node[nlabel] at (9.95,8.75) {$A_{m+2}$};

\node[vertex] (X1) at (0,5.0) {};
\node[nlabel] at (-0.9,5.0) {$X_1$};
\node[vertex] (X2) at (3.3,5.0) {};
\node[nlabel] at (2.45,5.0) {$X_2$};
\node[dots] at (5.5,5.1) {$\cdots$};
\node[vertex] (Xm) at (9.2,5.0) {};
\node[nlabel] at (8.15,4.85) {$X_{m+2}$};
\node[vertex] (X) at (12.8,5.1) {};
\node[nlabel] at (11.8,5.0) {$X$};

\node[vertex] (A1b) at (0,1.7) {};
\node[nlabel] at (0,0.95) {$A_1$};
\node[vertex] (A2b) at (3.3,1.7) {};
\node[nlabel] at (3.3,0.95) {$A_2$};
\node[dots] at (6.0,1.9) {$\cdots$};
\node[dots] at (6.2,1.05) {$\cdots$};
\node[vertex] (Amb) at (9.2,1.7) {};
\node[nlabel] at (9.5,0.95) {$A_{m+2}$};
\node[vertex] (A1r) at (12.9,1.7) {};
\node[nlabel] at (12.9,0.95) {$A_1$};

\draw[edge] (A1t.south east) -- (X2.north west);
\draw[edge] (A1t.east)       -- (Xm.north west);
\draw[edge] (A1t.east)       -- (X.north west);
\draw[edge] (A2t.south west) -- (X1.north east);
\draw[edge] (A2t.south east) -- (Xm.north west);
\draw[edge] (A2t.east)       -- (X.west);
\draw[edge] (Amt.west)       -- (X1.north east);
\draw[edge] (Amt.south west) -- (X2.north east);
\draw[edge] (Amt.south east) -- (X.north east);

\node[dots] at (0.9,7.0) {$\cdots$};
\node[dots] at (3.9,7.45) {$\cdots$};
\node[dots] at (10.2,7.45) {$\cdots$};
\node[dots] at (10.65,6.95) {$\cdots$};
\node[dots] at (12.2,5.95) {$\cdots$};

\draw[edge] (X1.south) -- (A1b.north);
\draw[edge] (X2.south) -- (A2b.north);
\draw[edge] (Xm.south) -- (Amb.north);
\draw[edge] (X.south west) -- (A1b.north east);
\draw[edge] (X.south west) -- (A2b.north east);
\draw[edge] (X.south west) -- (Amb.north east);
\draw[edge] (X2.south east) -- (A1r.north west);
\draw[edge] (Xm.south east) -- (A1r.north west);

\node[dots] at (11.5,4.3) {$\cdots$};
\node[dots] at (11.1,2.65) {$\cdots$};
\end{tikzpicture}%
}
\caption{Char-$m$ network, for $m\geq 2$.}
\end{subfigure}\hfill
\begin{subfigure}[t]{0.49\textwidth}
\centering
\resizebox{\linewidth}{!}{%
\begin{tikzpicture}[
    x=0.95cm,
    y=0.95cm,
    >=latex,
    vertex/.style={
        circle,
        draw,
        minimum size=8mm,
        inner sep=0pt,
        line width=0.7pt
    },
    edge/.style={
        ->,
        line width=0.7pt
    },
    nlabel/.style={
        font=\Large
    },
    dots/.style={
        font=\Large
    }
]

\node[vertex] (A1t) at (0,8.0) {};
\node[nlabel] at (0,8.75) {$A_1$};
\node[vertex] (A2t) at (3.3,8.0) {};
\node[nlabel] at (3.3,8.75) {$A_2$};
\node[dots] at (6.2,8.55) {$\cdots$};
\node[dots] at (6.2,7.95) {$\cdots$};
\node[vertex] (Amt) at (9.7,8.0) {};
\node[nlabel] at (9.95,8.75) {$A_{m+2}$};

\node[vertex] (X1) at (0,5.0) {};
\node[nlabel] at (-0.9,5.0) {$X_1$};
\node[vertex] (X2) at (3.3,5.0) {};
\node[nlabel] at (2.45,5.0) {$X_2$};
\node[dots] at (5.5,5.1) {$\cdots$};
\node[vertex] (Xm) at (9.2,5.0) {};
\node[nlabel] at (8.15,4.85) {$X_{m+2}$};
\node[vertex] (X) at (12.8,5.1) {};
\node[nlabel] at (11.8,5.0) {$X$};

\node[vertex] (A1b) at (0,1.7) {};
\node[nlabel] at (0,0.95) {$A_1$};
\node[vertex] (A2b) at (3.3,1.7) {};
\node[nlabel] at (3.3,0.95) {$A_2$};
\node[dots] at (6.0,1.9) {$\cdots$};
\node[dots] at (6.2,1.05) {$\cdots$};
\node[vertex] (Amb) at (9.2,1.7) {};
\node[nlabel] at (9.5,0.95) {$A_{m+2}$};
\node[vertex] (A1r) at (12.9,1.7) {};
\node[nlabel] at (12.9,0.95) {$A_1$};

\draw[edge] (A1t.south east) -- (X2.north west);
\draw[edge] (A1t.east)       -- (Xm.north west);
\draw[edge] (A1t.east)       -- (X.north west);
\draw[edge] (A2t.south west) -- (X1.north east);
\draw[edge] (A2t.south east) -- (Xm.north west);
\draw[edge] (A2t.east)       -- (X.west);
\draw[edge] (Amt.west)       -- (X1.north east);
\draw[edge] (Amt.south west) -- (X2.north east);
\draw[edge] (Amt.south east) -- (X.north east);

\node[dots] at (0.9,7.0) {$\cdots$};
\node[dots] at (3.9,7.45) {$\cdots$};
\node[dots] at (10.2,7.45) {$\cdots$};
\node[dots] at (10.65,6.95) {$\cdots$};
\node[dots] at (12.2,5.95) {$\cdots$};

\draw[edge] (X1.south) -- (A1b.north);
\draw[edge] (X2.south) -- (A2b.north);
\draw[edge] (Xm.south) -- (Amb.north);
\draw[edge] (X.south west) -- (A1b.north east);
\draw[edge] (X.south west) -- (A2b.north east);
\draw[edge] (X.south west) -- (Amb.north east);
\draw[edge] (X1.south east) -- (A1r.north west);
\draw[edge] (X2.south east) -- (A1r.north west);
\draw[edge] (Xm.south east) -- (A1r.north west);

\node[dots] at (11.5,4.3) {$\cdots$};
\node[dots] at (11.1,2.65) {$\cdots$};
\end{tikzpicture}%
}
\caption{Non-Char-$(m+1)$ network, for $m\geq 1$.}
\label{Figura 1-1}
\end{subfigure}

\caption{The two network families considered in this paper: (a) the Char-$m$ network, for $m\geq 2$, and (b) the non-Char-$(m+1)$ network, for $m\geq 1$.}
\label{Figura 1}

\end{figure}
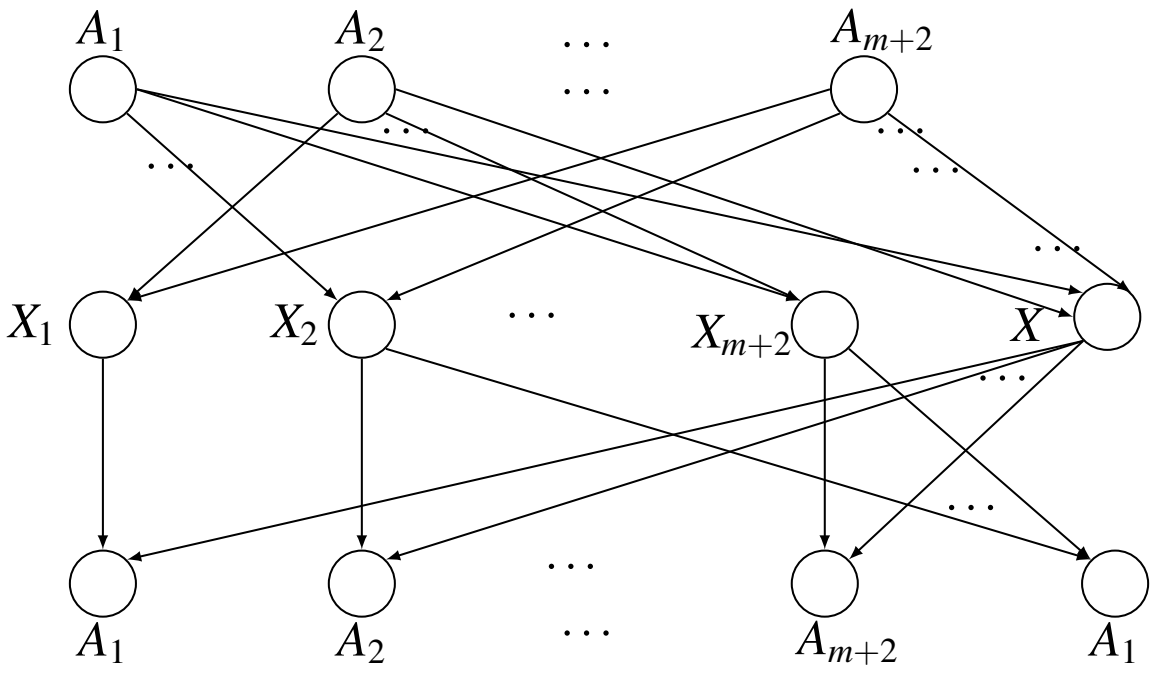
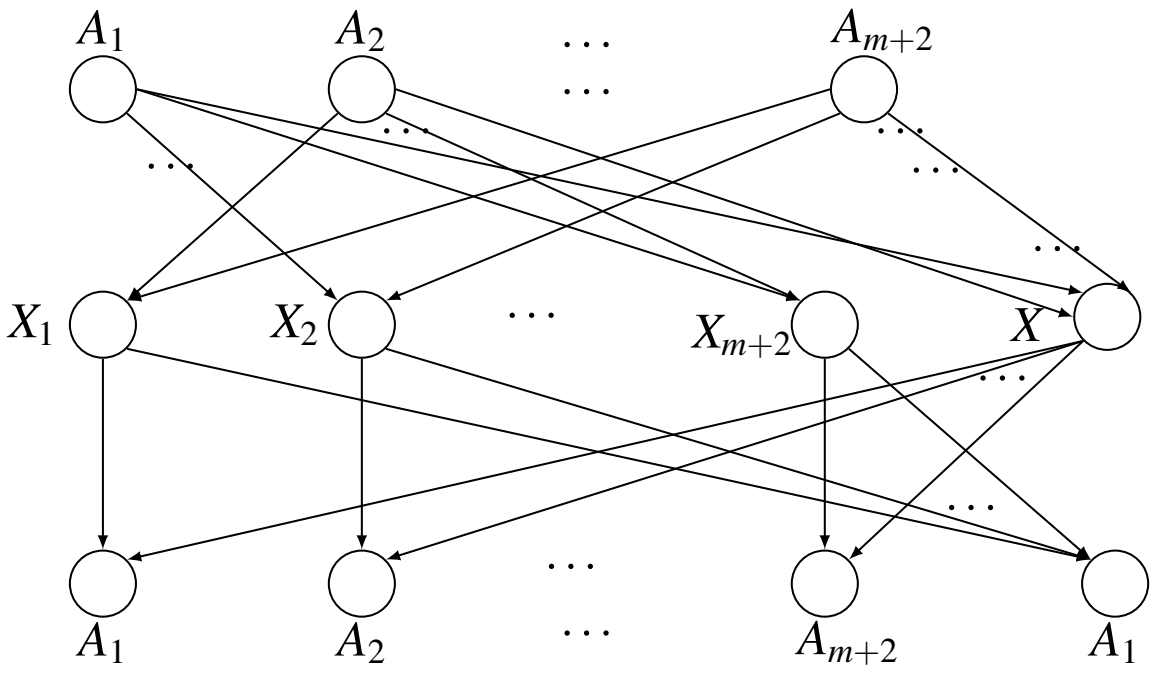

For $m\geq2$, the network in panel (a) of Figure \ref{Figura 1} is called the
Char-$m$ network. This network has $m+2$ sources, $m+3$ intermediate
nodes, and $m+3$ receivers \cite{ref5}.
For a $(k,n)$-code, let $A_i$, $X_i$, $i\leq m+2$, and $X$
be the random variables representing the messages, with the source
messages independent and uniformly distributed over the $k$-tuples
of the alphabet. Using entropy in alphabet units, we have
$\mathrm{H}(A_i)=k$, $\mathrm{H}(X_i)\leq n$ for $i\leq m+2$,
and $\mathrm{H}(X)\leq n$. Each source
node carries a message $A_{i}$, and each receiver demands one of
them. Each intermediate node receives and sends a message $X_{i}$
or $X$. Since $X_{m+2}$ is a function of the other
source messages and $A_{m+2}$ is recoverable from
$(X_{m+2},X)$, we have
$\mathrm H(A_{m+2}\mid A_i,\ i\leq m+1,\ X)=0$.
Consequently,

\[
\begin{aligned}
(m+2)k
&= \mathrm{H}(A_i : i \leq m+2) \\
&\leq \mathrm{H}(A_i, X : i \leq m+2) \\
&= \mathrm{H}(A_i, X : i \leq m+1) \\
&\leq \sum_{i\leq m+1}\mathrm{H}(A_i) + \mathrm{H}(X) \\
&\leq (m+1)k+n.
\end{aligned}
\]
Then $\nicefrac{k}{n}\leq1$ for any $\left(k,n\right)$-code. This rate is
achievable by the $(1,1)$-linear code over a finite field $\mathbb{F}$
whose characteristic divides $m$ given by
\begin{equation}
\label{eq:counterexample-subspaces}
\begin{aligned}
A_i&=\langle e_i\rangle,
&& e_i\text{ is the }i\text{-th canonical basis vector of }
\mathbb{F}^{m+2},\\
X_i&=\langle x_i\rangle,
&& x_i=\sum_{\substack{1\leq j\leq m+2\\ j\neq i}}e_j,\\
X&=\langle x\rangle,
&& x=\sum_{j=1}^{m+2}e_j,
\qquad 1\leq i\leq m+2.
\end{aligned}
\end{equation}
The first $m+2$ receivers can decode their messages since $e_{i}=x-x_{i}$.
For the last receiver to decode its message, the condition on the
characteristic of the field becomes essential, since
\[
\sum_{i=2}^{m+2} x_i
=
\sum_{i=2}^{m+2}\sum_{\substack{j=1 \\ j\neq i}}^{m+2} e_j
=
e_1 + m\sum_{i=1}^{m+2} e_i
=
e_1.
\]
Therefore, the linear coding capacity of the Char-\(m\) network over finite fields whose characteristic divides \(m\) is one. Over finite fields whose characteristic does not divide \(m\), the linear coding capacity is at most $\frac{2m+2}{2m+3}$, as established in \cite{ref5}.

\begin{figure}[H]
\centering

\tikzset{
    networkvertex/.style={
        circle,
        draw,
        minimum size=7mm,
        inner sep=0pt,
        line width=0.7pt
    },
    networkedge/.style={
        ->,
        >=latex,
        line width=0.65pt
    },
    sourcelabel/.style={
        font=\large
    },
    edgelabel/.style={
        font=\small
    }
}

\begin{minipage}[t]{0.32\textwidth}
\centering
\resizebox{\linewidth}{!}{%
\begin{tikzpicture}[x=0.72cm,y=0.80cm]

\node[networkvertex] (A1) at (0,7.8) {};
\node[sourcelabel] at (0,8.55) {$A_1$};

\node[networkvertex] (A2) at (2.8,7.8) {};
\node[sourcelabel] at (2.8,8.55) {$A_2$};

\node[networkvertex] (A3) at (5.6,7.8) {};
\node[sourcelabel] at (5.6,8.55) {$A_3$};

\node[networkvertex] (A4) at (8.4,7.8) {};
\node[sourcelabel] at (8.4,8.55) {$A_4$};

\node[networkvertex] (X1) at (0,4.2) {};
\node[edgelabel] at (-0.85,4.2) {$X_1$};

\node[networkvertex] (X2) at (2.8,4.2) {};
\node[edgelabel] at (1.9,4.2) {$X_2$};

\node[networkvertex] (X3) at (5.6,4.2) {};
\node[edgelabel] at (4.7,4.2) {$X_3$};

\node[networkvertex] (X4) at (8.4,4.2) {};
\node[edgelabel] at (7.5,4.2) {$X_4$};

\node[networkvertex] (X) at (11.1,4.2) {};
\node[edgelabel] at (10.35,4.35) {$X$};

\node[networkvertex] (B1) at (0,0.8) {};
\node[sourcelabel] at (0,0.05) {$A_1$};

\node[networkvertex] (B2) at (2.8,0.8) {};
\node[sourcelabel] at (2.8,0.05) {$A_2$};

\node[networkvertex] (B3) at (5.6,0.8) {};
\node[sourcelabel] at (5.6,0.05) {$A_3$};

\node[networkvertex] (B4) at (8.4,0.8) {};
\node[sourcelabel] at (8.4,0.05) {$A_4$};

\node[networkvertex] (B1r) at (11.1,0.8) {};
\node[sourcelabel] at (11.1,0.05) {$A_1$};

\draw[networkedge] (A1.south east) -- (X2.north west);
\draw[networkedge] (A1.east) -- (X3.north west);
\draw[networkedge] (A1.east) -- (X4.north west);
\draw[networkedge] (A1.east) -- (X.north west);

\draw[networkedge] (A2.south west) -- (X1.north east);
\draw[networkedge] (A2.south east) -- (X3.north west);
\draw[networkedge] (A2.east) -- (X4.north west);
\draw[networkedge] (A2.east) -- (X.north west);

\draw[networkedge] (A3.south west) -- (X1.north east);
\draw[networkedge] (A3.south west) -- (X2.north east);
\draw[networkedge] (A3.south east) -- (X4.north west);
\draw[networkedge] (A3.east) -- (X.north west);

\draw[networkedge] (A4.south west) -- (X1.north east);
\draw[networkedge] (A4.south west) -- (X2.north east);
\draw[networkedge] (A4.south west) -- (X3.north east);
\draw[networkedge] (A4.south east) -- (X.north);

\draw[networkedge] (X1.south) -- (B1.north);
\draw[networkedge] (X2.south) -- (B2.north);
\draw[networkedge] (X3.south) -- (B3.north);
\draw[networkedge] (X4.south) -- (B4.north);

\draw[networkedge] (X.south west) -- (B1.north east);
\draw[networkedge] (X.south west) -- (B2.north east);
\draw[networkedge] (X.south west) -- (B3.north east);
\draw[networkedge] (X.south west) -- (B4.north east);

\draw[networkedge] (X2.south east) -- (B1r.north west);
\draw[networkedge] (X3.south east) -- (B1r.north west);
\draw[networkedge] (X4.south east) -- (B1r.north west);

\end{tikzpicture}%
}

\par\smallskip
{\small (a) Char-$2$ network}
\end{minipage}
\hfill
\begin{minipage}[t]{0.32\textwidth}
\centering
\resizebox{\linewidth}{!}{%
\begin{tikzpicture}[x=0.72cm,y=0.80cm]

\node[networkvertex] (A1) at (0,7.8) {};
\node[sourcelabel] at (0,8.55) {$A_1$};

\node[networkvertex] (A2) at (2.8,7.8) {};
\node[sourcelabel] at (2.8,8.55) {$A_2$};

\node[networkvertex] (A3) at (5.6,7.8) {};
\node[sourcelabel] at (5.6,8.55) {$A_3$};

\node[networkvertex] (A4) at (8.4,7.8) {};
\node[sourcelabel] at (8.4,8.55) {$A_4$};

\node[networkvertex] (X1) at (0,4.2) {};
\node[edgelabel] at (-0.85,4.2) {$X_1$};

\node[networkvertex] (X2) at (2.8,4.2) {};
\node[edgelabel] at (1.9,4.2) {$X_2$};

\node[networkvertex] (X3) at (5.6,4.2) {};
\node[edgelabel] at (4.7,4.2) {$X_3$};

\node[networkvertex] (X4) at (8.4,4.2) {};
\node[edgelabel] at (7.5,4.2) {$X_4$};

\node[networkvertex] (X) at (11.1,4.2) {};
\node[edgelabel] at (10.35,4.35) {$X$};

\node[networkvertex] (B1) at (0,0.8) {};
\node[sourcelabel] at (0,0.05) {$A_1$};

\node[networkvertex] (B2) at (2.8,0.8) {};
\node[sourcelabel] at (2.8,0.05) {$A_2$};

\node[networkvertex] (B3) at (5.6,0.8) {};
\node[sourcelabel] at (5.6,0.05) {$A_3$};

\node[networkvertex] (B4) at (8.4,0.8) {};
\node[sourcelabel] at (8.4,0.05) {$A_4$};

\node[networkvertex] (B1r) at (11.1,0.8) {};
\node[sourcelabel] at (11.1,0.05) {$A_1$};

\draw[networkedge] (A1.south east) -- (X2.north west);
\draw[networkedge] (A1.east) -- (X3.north west);
\draw[networkedge] (A1.east) -- (X4.north west);
\draw[networkedge] (A1.east) -- (X.north west);

\draw[networkedge] (A2.south west) -- (X1.north east);
\draw[networkedge] (A2.south east) -- (X3.north west);
\draw[networkedge] (A2.east) -- (X4.north west);
\draw[networkedge] (A2.east) -- (X.north west);

\draw[networkedge] (A3.south west) -- (X1.north east);
\draw[networkedge] (A3.south west) -- (X2.north east);
\draw[networkedge] (A3.south east) -- (X4.north west);
\draw[networkedge] (A3.east) -- (X.north west);

\draw[networkedge] (A4.south west) -- (X1.north east);
\draw[networkedge] (A4.south west) -- (X2.north east);
\draw[networkedge] (A4.south west) -- (X3.north east);
\draw[networkedge] (A4.south east) -- (X.north);

\draw[networkedge] (X1.south) -- (B1.north);
\draw[networkedge] (X2.south) -- (B2.north);
\draw[networkedge] (X3.south) -- (B3.north);
\draw[networkedge] (X4.south) -- (B4.north);

\draw[networkedge] (X.south west) -- (B1.north east);
\draw[networkedge] (X.south west) -- (B2.north east);
\draw[networkedge] (X.south west) -- (B3.north east);
\draw[networkedge] (X.south west) -- (B4.north east);

\draw[networkedge] (X1.south east) -- (B1r.north west);
\draw[networkedge] (X2.south east) -- (B1r.north west);
\draw[networkedge] (X3.south east) -- (B1r.north west);
\draw[networkedge] (X4.south east) -- (B1r.north west);

\end{tikzpicture}%
}

\par\smallskip
{\small (b) non-Char-$3$ network}
\end{minipage}
\hfill
\begin{minipage}[t]{0.25\textwidth}
\centering
\resizebox{\linewidth}{!}{%
\begin{tikzpicture}[x=0.72cm,y=0.80cm]

\node[networkvertex] (A1) at (0,7.8) {};
\node[sourcelabel] at (0,8.55) {$A_1$};

\node[networkvertex] (A2) at (4.2,7.8) {};
\node[sourcelabel] at (4.2,8.55) {$A_2$};

\node[networkvertex] (A3) at (8.4,7.8) {};
\node[sourcelabel] at (8.4,8.55) {$A_3$};

\node[networkvertex] (X1) at (0,4.2) {};
\node[edgelabel] at (-0.85,4.2) {$X_1$};

\node[networkvertex] (X2) at (2.8,4.2) {};
\node[edgelabel] at (1.9,4.2) {$X_2$};

\node[networkvertex] (X3) at (5.6,4.2) {};
\node[edgelabel] at (4.7,4.2) {$X_3$};

\node[networkvertex] (X) at (8.4,4.2) {};
\node[edgelabel] at (7.65,4.35) {$X$};

\node[networkvertex] (B1) at (0,0.8) {};
\node[sourcelabel] at (0,0.05) {$A_1$};

\node[networkvertex] (B2) at (2.8,0.8) {};
\node[sourcelabel] at (2.8,0.05) {$A_2$};

\node[networkvertex] (B3) at (5.6,0.8) {};
\node[sourcelabel] at (5.6,0.05) {$A_3$};

\node[networkvertex] (B1r) at (8.4,0.8) {};
\node[sourcelabel] at (8.4,0.05) {$A_1$};

\draw[networkedge] (A1.south east) -- (X2.north west);
\draw[networkedge] (A1.east) -- (X3.north west);
\draw[networkedge] (A1.east) -- (X.north west);

\draw[networkedge] (A2.south west) -- (X1.north east);
\draw[networkedge] (A2.south east) -- (X3.north west);
\draw[networkedge] (A2.east) -- (X.north west);

\draw[networkedge] (A3.south west) -- (X1.north east);
\draw[networkedge] (A3.south west) -- (X2.north east);
\draw[networkedge] (A3.south east) -- (X.north);

\draw[networkedge] (X1.south) -- (B1.north);
\draw[networkedge] (X2.south) -- (B2.north);
\draw[networkedge] (X3.south) -- (B3.north);

\draw[networkedge] (X.south west) -- (B1.north east);
\draw[networkedge] (X.south west) -- (B2.north east);
\draw[networkedge] (X.south west) -- (B3.north east);

\draw[networkedge] (X1.south east) -- (B1r.north west);
\draw[networkedge] (X2.south east) -- (B1r.north west);
\draw[networkedge] (X3.south east) -- (B1r.north west);

\end{tikzpicture}%
}

\par\smallskip
{\small (c) non-Char-$2$ network}
\end{minipage}

\caption{Representative networks from the two families: 
(a) the Char-$2$ network, corresponding to $m=2$ in the Char-$m$ family; 
(b) the non-Char-$3$ network, corresponding to $m=2$ in the non-Char-$(m+1)$ family; and 
(c) the non-Char-$2$ network, corresponding to $m=1$ in the non-Char-$(m+1)$ family.}
\label{Figura ejemplos de char caso 2}

\end{figure}
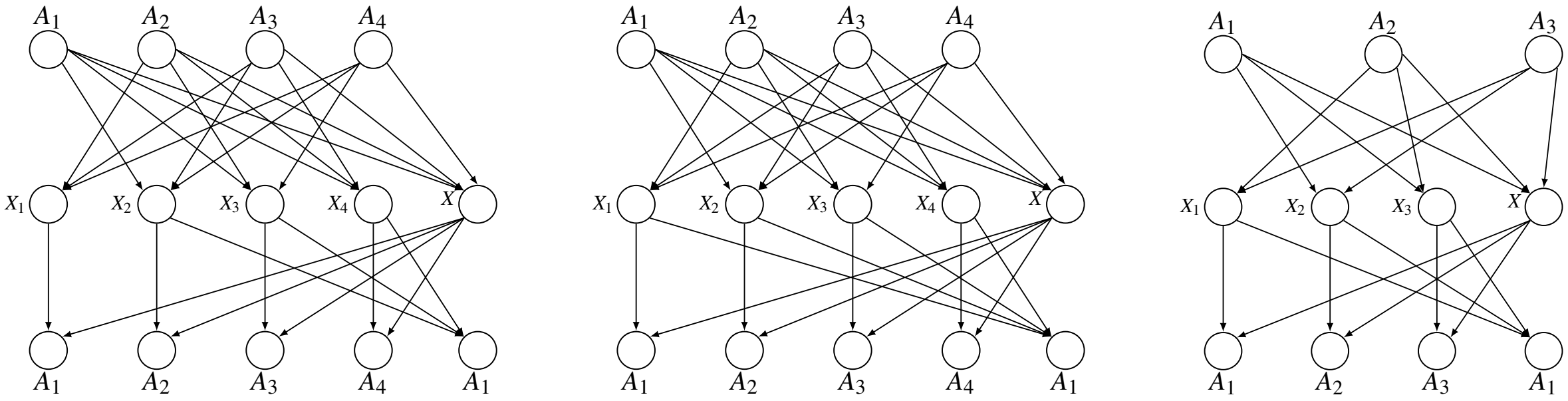

For \(m\geq1\), we refer to the network in panel (b) of Figure \ref{Figura 1} as the non-Char-\((m+1)\) network \cite{ref4}. For \(m\geq2\), the non-Char-\((m+1)\) network can be obtained from the Char-\(m\) network by adding the edge from \(X_1\) to the second terminal demanding \(A_1\). Equivalently, the Char-\(m\) network is obtained from the non-Char-\((m+1)\) network by removing this edge. This correspondence does not extend to \(m=1\): removing the corresponding edge from the non-Char-\(2\) network does not produce a member of the Char-\(m\) family, since the latter is defined only for \(m\geq2\). The same code is valid for this network whenever the field
characteristic does not divide $m+1$, since the last receiver can recover $e_{1}$ by
\[
\begin{aligned}
-x_1+\frac{1}{m+1}\sum_{i=1}^{m+2}x_i
&=
-\sum_{j=2}^{m+2}e_j
+\frac{1}{m+1}
\sum_{i=1}^{m+2}
\sum_{\substack{j\leq m+2\\ j\neq i}}e_j
&= e_1.
\end{aligned}
\]
Thus, the non-Char-\((m+1)\) network has linear coding capacity one over finite fields whose characteristic does not divide \(m+1\). Over fields whose characteristic divides \(m+1\), an established upper bound is $\frac{2m+3}{2m+4}$ \cite{ref4,ref5}. For \(m=1\), after an appropriate relabeling of its nodes, the non-Char-\(2\) network coincides with the non-Fano network and therefore has linear coding capacity \(\frac{5}{6}\) over fields of characteristic \(2\) \cite{ref7}. The upper bounds in \cite{ref4,ref5} were obtained using computational and matrix-based methods that did not rely on linear rank inequalities.

\begin{example}
For $m=2$, the Char-$2$ network is scalar-linearly solvable over
finite fields of characteristic $2$, whereas the non-Char-$3$ network
is scalar-linearly solvable over finite fields whose characteristic
does not divide $3$. For $m=1$, the non-Char-$2$ network is
scalar-linearly solvable over finite fields of characteristic
different from $2$. These three networks are shown in Figure
\ref{Figura ejemplos de char caso 2}: the Char-$2$ network in panel (a),
the non-Char-$3$ network in panel (b), and the non-Char-$2$ network in
panel (c).
\end{example}

\section{Inverse function method}

The characteristic-dependent behavior of the Char-$m$ and non-Char-$\left(m+1\right)$
networks suggests that their topology may be used to derive inequalities
whose validity also depends on the field characteristic. We now make
this connection explicit by applying the inverse function method to
these two network families. We first recall four lemmas that provide
the linear functions and subspaces required by the method.
\begin{lemma}
\label{lema 1 MFI}\cite{ref11}
For any subspaces $A_{1},\ldots,A_{r}$ of $V$, we have $\mathrm{H}\left(V\mid\underset{i\leq r}{\bigcap}A_{i}\right)\leq\underset{i\leq r}{\sum}\mathrm{H}\left(V\mid A_{i}\right)$.
\end{lemma}
\begin{lemma}
\cite{ref11} \label{lema 2 MFI}Let $A$ and $B$
be subspaces of $V$, let $f:A\rightarrow B$ be a linear function,
and let $B'$ be a subspace of $B$. Then $\mathrm{H}\left(A\mid f^{-1}\left(B'\right)\right)\leq\mathrm{H}\left(B\mid B'\right)$.
\end{lemma}
Throughout the remainder of the paper, $1$ denotes the canonical inclusion of the relevant domain subspace into $V$, while $0$ denotes the zero map on the domain under consideration.
\begin{lemma}
\cite{ref11} \label{lema 3 MFI}Let $A_{1}$, $\ldots$,
$A_{r}$, $B$ be subspaces of $V$. There exist linear functions
$f_{i}:B\rightarrow A_{i}$, $i\leq r$, such that $f_{1}+\cdots+f_{r}=1$
on a subspace of $B$ of codimension at most $\mathrm{H}\left(B\mid A_{i},i\leq r\right)$
in $B$.
\end{lemma}

\begin{lemma}
\cite{ref11} \label{lema 4 MFI}Let $A$, $B_{1}$,
$\ldots$, $B_{r}$ be subspaces of $V$, and let $f_{i}:A\rightarrow B_{i}$,
$i\leq r$ be linear functions such that $f_{1}+\cdots+f_{r}=0$ on
$A$. Then $f_{1}=\cdots=f_{r}=0$ on a subspace of $A$ of codimension
at most $\mathrm{H}\left(B_{1}\right)+\cdots+\mathrm{H}\left(B_{r}\right)-\mathrm{H}\left(B_{i},i\leq r\right)$
in $A$.
\end{lemma}

In the inverse function method, the linear maps associated with
the network edges are directed opposite to the flow of information.
Whenever linear maps with different stated codomains are added, we
implicitly compose them with the canonical inclusions of their
codomains into $V$. Thus, all such sums are regarded as linear maps
with values in $V$.

We formulate a single construction that applies to both network
families. The set $J$ specifies the indices of the intermediate
nodes connected to the last receiver, which requests $A_1$.
For the Char-$m$ network, $J=\{2,\ldots,m+2\}$, whereas for
the non-Char-$\left(m+1\right)$ network,
$J=\{1,\ldots,m+2\}$. We allow more general choices of $J$.
\begin{lemma}
\label{lem:There-exist-linear 1}
Let $m\geq1$, $I=\{1,\ldots,m+2\}$, and let
$J$ be a nonempty subset of $I$. For subspaces
$A_i$, $X_i$, $i\in I$, and $X$ of a finite-dimensional
vector space $V$, there exist linear functions
\[
\begin{aligned}
f_i^j &: X_i \to A_j,
&& i,j\in I,\quad j\neq i,\\
f^j &: X \to A_j,
&& j\in I,\\
g^i &: A_i \to X_i,
&& i\in I,\\
g_i &: A_i \to X,
&& i\in I,\\
h_i &: A_1 \to X_i,
&& i\in J,
\end{aligned}
\]
such that, on subspaces $\bar{A}_i\leq A_i$, $i\in I$,
\begin{equation}
\begin{aligned}
f^ig_i &= 1,\\
f_i^jg^i+f^jg_i &= 0,
\qquad j\in I\setminus\{i\},
\end{aligned}
\label{eq: gi inversa}
\end{equation}
and on a subspace $\hat{A}_1\leq A_1$,
\begin{equation}
\begin{aligned}
\sum_{j\in J\setminus\{1\}}f_j^1h_j &= 1,\\
\sum_{j\in J\setminus\{i\}}f_j^ih_j &= 0,
\qquad i\in I\setminus\{1\},
\end{aligned}
\label{eq:fj y hj inversas}
\end{equation}
with codimension bounds
\begin{equation}
\mathrm{H}(A_i\mid\bar{A}_i)\leq\Delta_{A_i},
\qquad i\in I,
\label{eq:13}
\end{equation}
and
\begin{equation}
\mathrm{H}(A_1\mid\hat{A}_1)
\leq\bar{\Delta}_{A_1}(J),
\label{eq:16}
\end{equation}
where, writing $A_T=\sum_{k\in T}A_k$ for $T\subseteq I$,
\[
\begin{aligned}
\Delta_{A_i}:={}&
\mathrm{H}(A_i\mid X_i,X)
+\mathrm{H}(X\mid A_I)+\mathrm{H}(X_i\mid A_{I\setminus\{i\}})+\sum_{k\in I}\mathrm{H}(A_k)
-\mathrm{H}(A_I),
\end{aligned}
\]
and
\[
\begin{aligned}
\bar{\Delta}_{A_1}(J):={}&
\mathrm{H}(A_1\mid X_k,\ k\in J)+\sum_{k\in J}
\mathrm{H}(X_k\mid A_{I\setminus\{k\}})+\sum_{k\in I}\mathrm{H}(A_k)
-\mathrm{H}(A_I).
\end{aligned}
\]
\end{lemma}

\begin{proof}
By Lemma \ref{lema 3 MFI}, there exist linear functions
$f_i^j$, $f^j$, $g^i$, $g_i$, and $h_i$, as specified
above, such that
\[
\begin{aligned}
\sum_{j\in I\setminus\{i\}}f_i^j &=1
&&\text{on }X_i'\leq X_i, \text{where }\mathrm{H}(X_i\mid X_i')
\leq
\mathrm{H}(X_i\mid A_j,\ j\in I\setminus\{i\}),\\
\sum_{j\in I}f^j &=1
&&\text{on }X'\leq X, \text{where }\mathrm{H}(X\mid X')
\leq
\mathrm{H}(X\mid A_j,\ j\in I),\\
g^i+g_i &=1
&&\text{on }A_i'\leq A_i, \text{where }\mathrm{H}(A_i\mid A_i')
\leq
\mathrm{H}(A_i\mid X_i,X),\\
\sum_{i\in J}h_i &=1
&&\text{on }A_1^+\leq A_1, \text{where }\mathrm{H}(A_1\mid A_1^+)
\leq
\mathrm{H}(A_1\mid X_i,\ i\in J).
\end{aligned}
\]
Define
\[
A_i'':=
A_i'\cap(g^i)^{-1}(X_i')
\cap g_i^{-1}(X'),
\qquad i\in I,
\]
and
\[
A_1^{++}:=
A_1^+\cap\bigcap_{i\in J}h_i^{-1}(X_i').
\]
On $A_i''$,
\[
\begin{aligned}
f^ig_i+
\sum_{j\in I\setminus\{i\}}
\left(f_i^jg^i+f^jg_i\right)
&=
\left(\sum_{j\in I}f^j\right)g_i
+\left(\sum_{j\in I\setminus\{i\}}f_i^j\right)g^i\\
&=g_i+g^i=1.
\end{aligned}
\]
Similarly, on $A_1^{++}$,
\[
\begin{aligned}
\sum_{i\in I}
\sum_{j\in J\setminus\{i\}}f_j^ih_j
&=
\sum_{j\in J}
\left(
\sum_{i\in I\setminus\{j\}}f_j^i
\right)h_j\\
&=\sum_{j\in J}h_j=1.
\end{aligned}
\]
By Lemmas \ref{lema 1 MFI} and \ref{lema 2 MFI},
\[
\begin{aligned}
\mathrm{H}(A_i\mid A_i'')
&\leq
\mathrm{H}(A_i\mid A_i')
+\mathrm{H}(X_i\mid X_i')
+\mathrm{H}(X\mid X')\\
&\leq
\mathrm{H}(A_i\mid X_i,X)
+\mathrm{H}(X\mid A_j,\ j\in I)+
\mathrm{H}(X_i\mid A_j,\ j\in I\setminus\{i\}),
\end{aligned}
\]
and
\[
\begin{aligned}
\mathrm{H}(A_1\mid A_1^{++})
&\leq
\mathrm{H}(A_1\mid A_1^+)
+\sum_{i\in J}\mathrm{H}(X_i\mid X_i')\\
&\leq
\mathrm{H}(A_1\mid X_i,\ i\in J)+
\sum_{i\in J}
\mathrm{H}(X_i\mid A_j,\ j\in I\setminus\{i\}).
\end{aligned}
\]
Applying Lemma \ref{lema 4 MFI} on $A_i''$ to
$f^ig_i-1$ and $f_i^jg^i+f^jg_i$,
$j\in I\setminus\{i\}$, we obtain a subspace
$\bar{A}_i\leq A_i''$ on which
\eqref{eq: gi inversa} holds, with $\mathrm{H}(A_i''\mid\bar{A}_i)
\leq
\sum_{k\in I}\mathrm{H}(A_k)
-\mathrm{H}(A_k:k\in I)$. Consequently,
$\mathrm{H}(A_i\mid\bar{A}_i)\leq\Delta_{A_i}$. Similarly, applying Lemma \ref{lema 4 MFI} on
$A_1^{++}$ to
\[
\sum_{j\in J\setminus\{1\}}f_j^1h_j-1
\quad\text{and}\quad
\sum_{j\in J\setminus\{i\}}f_j^ih_j,
\qquad i\in I\setminus\{1\},
\]
we obtain a subspace $\hat{A}_1\leq A_1^{++}$
on which \eqref{eq:fj y hj inversas} holds, with
\[
\mathrm{H}(A_1^{++}\mid\hat{A}_1)
\leq
\sum_{k\in I}\mathrm{H}(A_k)
-\mathrm{H}(A_k:k\in I).
\]
Thus,
$\mathrm{H}(A_1\mid\hat{A}_1)
\leq\bar{\Delta}_{A_1}(J)$.
\end{proof}

We write
\[
\bar{\Delta}_{A_1}:=
\bar{\Delta}_{A_1}(I\setminus\{1\}),
\qquad
\bar{\Delta}_{A_1}^{*}:=
\bar{\Delta}_{A_1}(I)
\]
for the codimension bounds associated with the two network families.

\begin{definition}
\label{def:char-m-auxiliary-subspaces}
Under the assumptions of Lemma
\ref{lem:There-exist-linear 1}, let
$K=J\setminus\{1\}$, assume that $|K|\geq2$,
and fix an index $b\in K$. Define
\[
\tilde{A}_i:=g_i(\bar{A}_i),
\qquad i\in I.
\]
Furthermore, let
\[
\check{A}_b:=
f^b\left(\bigcap_{i\in K}\tilde{A}_i\right)
\leq\bar{A}_b,
\]
and, for $i\in J\setminus\{b\}$, let
\[
\check{A}_i:=
f^i\left(\tilde{A}_b\cap\tilde{A}_i\right)
\leq\bar{A}_i.
\]
For $i\in J$, define
\[
S_i:=
\left\{
s\in A_1:
h_i(s)\in g^i(\check{A}_i)
\right\},
\qquad
S:=\hat{A}_1\cap\bigcap_{i\in J}S_i.
\]
\end{definition}

\begin{lemma}
\label{lem:char-m-auxiliary-properties}
With the notation of Definition
\ref{def:char-m-auxiliary-subspaces}, the restricted maps
$g_i|_{\bar{A}_i}$ and $f^i|_{\tilde{A}_i}$ are inverses
of each other for every $i\in I$.
Moreover, $g^i$ is one-to-one on $\check{A}_i$
for every $i\in J$, and
\[
\mathrm{H}(\check{A}_b)
=
\mathrm{H}\left(\bigcap_{i\in K}\tilde{A}_i\right),
\qquad
\mathrm{H}(\check{A}_i)
=
\mathrm{H}(\tilde{A}_b\cap\tilde{A}_i),
\quad i\in J\setminus\{b\}.
\]
\end{lemma}

\begin{proof}
By the first equation in \eqref{eq: gi inversa},
the restricted maps $g_i|_{\bar{A}_i}$ and
$f^i|_{\tilde{A}_i}$ are inverses of each other.
Consequently,
\[
g_b(\check{A}_b)
=
\bigcap_{i\in K}\tilde{A}_i,
\qquad
g_i(\check{A}_i)
=
\tilde{A}_b\cap\tilde{A}_i,
\quad i\in J\setminus\{b\}.
\]
These identities imply the corresponding dimension equalities. Since $|K|\geq2$, fix $k\in K\setminus\{b\}$.
As $g_b(\check{A}_b)\subseteq\tilde{A}_k$
and $f^k$ is one-to-one on $\tilde{A}_k$,
the composition $f^kg_b$ is one-to-one on
$\check{A}_b$. From \eqref{eq: gi inversa},
$f_b^kg^b=-f^kg_b$ on $\check{A}_b$,
and hence $g^b$ is one-to-one on $\check{A}_b$. Similarly, for $i\in J\setminus\{b\}$,
$g_i(\check{A}_i)\subseteq\tilde{A}_b$.
Since $f^b$ is one-to-one on $\tilde{A}_b$,
the identity $f_i^bg^i=-f^bg_i$ on
$\check{A}_i$ implies that $g^i$ is one-to-one
on $\check{A}_i$.
\end{proof}

The choice of the intersections in Definition
\ref{def:char-m-auxiliary-subspaces} is motivated by the
following elimination argument. The intersection associated with $b$
contains all the spaces needed for the remaining equations, whereas
the pairwise intersections ensure that the equation indexed by $b$
can be lifted from a projected identity to a vector identity.

\begin{lemma}
\label{lem:If-the-characteristic S nulo 1}
With the notation of Definition
\ref{def:char-m-auxiliary-subspaces}, let $r=|K|$.
For every $s\in S$, there exist elements
\[
u\in\bigcap_{i\in K}\tilde{A}_i,
\qquad
v\in\tilde{A}_1,
\]
with $v=0$ whenever $1\notin J$, such that
\[
(r-1)u+v=0,
\qquad
s=-rf^1(u).
\]
Consequently, $S=\langle0\rangle$ whenever either
of the following conditions holds:
\begin{enumerate}
\item $1\notin J$ and $r-1$ is nonzero in $\mathbb{F}$;
\item $1\in J$ and $r=0$ in $\mathbb{F}$.
\end{enumerate}
\end{lemma}

\begin{proof}
Let $s\in S$. For every $i\in J$, there exists
$a_i\in\check{A}_i$ such that
$h_i(s)=g^i(a_i)$. By \eqref{eq:fj y hj inversas}
and \eqref{eq: gi inversa}, we obtain
\[
\begin{aligned}
s
&=\sum_{j\in K}f_j^1g^j(a_j)
=-\sum_{j\in K}f^1g_j(a_j),\\
0
&=\sum_{j\in J\setminus\{i\}}f_j^ig^j(a_j)
=-\sum_{j\in J\setminus\{i\}}f^ig_j(a_j),
\qquad i\in K.
\end{aligned}
\]
Put $u_i=g_i(a_i)$ for $i\in J$.
By Definition \ref{def:char-m-auxiliary-subspaces},
\[
u_b\in\bigcap_{i\in K}\tilde{A}_i,
\qquad
u_i\in\tilde{A}_b\cap\tilde{A}_i,
\quad i\in J\setminus\{b\}.
\]
In particular,
$\sum_{j\in J\setminus\{b\}}u_j\in\tilde{A}_b$.
Since
$f^b\left(\sum_{j\in J\setminus\{b\}}u_j\right)=0$
and $f^b$ is one-to-one on $\tilde{A}_b$,
it follows that
\begin{equation}
\sum_{j\in J\setminus\{b\}}u_j=0.
\label{eq:lemma9-sum-zero}
\end{equation}
For every $i\in K\setminus\{b\}$, we have $\sum_{j\in J\setminus\{i\}}u_j
=u_b-u_i\in\tilde{A}_i$. Since $f^i(u_b-u_i)=0$ and $f^i$ is one-to-one
on $\tilde{A}_i$, we obtain $u_i=u_b$ for all $i\in K$. Let $u=u_b$ and put
\[
v=
\begin{cases}
0, & 1\notin J,\\
u_1, & 1\in J.
\end{cases}
\]
Then \eqref{eq:lemma9-sum-zero} gives $(r-1)u+v=0$.
Furthermore, $s=-\sum_{j\in K}f^1(u_j)=-rf^1(u)$.
If $1\notin J$ and $r-1\neq0$ in $\mathbb F$, then $u=0$.
If $1\in J$ and $r=0$ in $\mathbb F$, the last
identity gives $s=0$ directly.
In either case, $S=\langle0\rangle$.
\end{proof}

\begin{lemma}
\label{lem:auxiliary-codimension-bound}
With the notation of Definition
\ref{def:char-m-auxiliary-subspaces}, let $r=|K|$.
Then, for every $i\in J\setminus\{b\}$,
\[
\begin{aligned}
\mathrm{H}(A_1\mid S_i)
\leq{}&
\Delta_{A_b}+\Delta_{A_i}
+\mathrm{H}(X)+\mathrm{H}(X_i)-\mathrm{H}(A_b)-\mathrm{H}(A_i),
\end{aligned}
\]
and
\[
\begin{aligned}
\mathrm{H}(A_1\mid S_b)
\leq{}&
\sum_{i\in K}\Delta_{A_i}
+(r-1)\mathrm{H}(X)+\mathrm{H}(X_b)
-\sum_{i\in K}\mathrm{H}(A_i).
\end{aligned}
\]
Moreover,
\[
\mathrm{H}(A_1\mid S)
\leq
\bar{\Delta}_{A_1}(J)
+\sum_{i\in J}\mathrm{H}(A_1\mid S_i).
\]
\end{lemma}

\begin{proof}
By Lemma \ref{lema 2 MFI} and
Lemma \ref{lem:char-m-auxiliary-properties},
for every $i\in J\setminus\{b\}$,
\[
\begin{aligned}
\mathrm{H}(A_1\mid S_i)
&\leq
\mathrm{H}(X_i\mid g^i(\check{A}_i))\\
&=
\mathrm{H}(X_i)
-\mathrm{H}(\tilde{A}_b\cap\tilde{A}_i)\\
&\leq
\mathrm{H}(X)+\mathrm{H}(X_i)
-\mathrm{H}(\tilde{A}_b)-\mathrm{H}(\tilde{A}_i)\\
&=
\mathrm{H}(X)+\mathrm{H}(X_i)
-\mathrm{H}(\bar{A}_b)-\mathrm{H}(\bar{A}_i)\\
&\leq
\Delta_{A_b}+\Delta_{A_i}
+\mathrm{H}(X)+\mathrm{H}(X_i)
-\mathrm{H}(A_b)-\mathrm{H}(A_i),
\end{aligned}
\]
where the third line follows from Lemma \ref{lema 1 MFI}
and the last from \eqref{eq:13}.
Similarly,
\[
\begin{aligned}
\mathrm{H}(A_1\mid S_b)
&\leq
\mathrm{H}(X_b\mid g^b(\check{A}_b))\\
&=
\mathrm{H}(X_b)
-\mathrm{H}\left(\bigcap_{i\in K}\tilde{A}_i\right)\\
&\leq
(r-1)\mathrm{H}(X)+\mathrm{H}(X_b)
-\sum_{i\in K}\mathrm{H}(\tilde{A}_i)\\
&\leq
\sum_{i\in K}\Delta_{A_i}
+(r-1)\mathrm{H}(X)+\mathrm{H}(X_b)
-\sum_{i\in K}\mathrm{H}(A_i).
\end{aligned}
\]
Finally, by the definition of $S$,
Lemma \ref{lema 1 MFI} and \eqref{eq:16},
\[
\begin{aligned}
\mathrm{H}(A_1\mid S)
&\leq
\mathrm{H}(A_1\mid\hat{A}_1)
+\sum_{i\in J}\mathrm{H}(A_1\mid S_i)\\
&\leq
\bar{\Delta}_{A_1}(J)
+\sum_{i\in J}\mathrm{H}(A_1\mid S_i).
\end{aligned}
\]
\end{proof}

\begin{theorem}
\label{thm:general-char-rank-inequality}
Let $m\geq1$, $I=\{1,\ldots,m+2\}$,
$J\subseteq I$, $K=J\setminus\{1\}$, $r=|K|\geq2$,
and $b\in K$. Set $\varepsilon=1$ if $1\in J$ and
$\varepsilon=0$ otherwise. For subspaces $A_i$, $X_i$,
$i\in I$, and $X$ of a finite-dimensional vector space $V$
over a field $\mathbb{F}$, consider the inequality
\begin{equation}
\label{eq:general-char-rank-inequality}
\begin{aligned}
(1+\varepsilon)\mathrm{H}(A_1)
+(r+\varepsilon)\mathrm{H}(A_b)
+2\sum_{i\in K\setminus\{b\}}\mathrm{H}(A_i)
&\leq (2r+\varepsilon-2)\mathrm{H}(X)
+\sum_{i\in J}\mathrm{H}(X_i)
+\bar{\Delta}_{A_1}(J)\\
&\quad+\varepsilon\Delta_{A_1}
+(r+\varepsilon)\Delta_{A_b}
+2\sum_{i\in K\setminus\{b\}}\Delta_{A_i},
\end{aligned}
\end{equation}
where $\Delta_{A_i}$ and $\bar{\Delta}_{A_1}(J)$
are defined in Lemma \ref{lem:There-exist-linear 1}.
The inequality holds for every such subspace arrangement over
$\mathbb{F}$, in ambient spaces of arbitrary finite dimension,
if and only if either
\begin{enumerate}
\item $\varepsilon=0$ and $r-1$ is nonzero in $\mathbb{F}$, or
\item $\varepsilon=1$ and $r=0$ in $\mathbb{F}$.
\end{enumerate}
In each excluded characteristic, it fails for a configuration
in an ambient space of dimension $r+1$.
\end{theorem}

\begin{proof}
Suppose that one of the two characteristic conditions holds.
By Lemma \ref{lem:If-the-characteristic S nulo 1},
$S=\langle0\rangle$. Summing the bounds in
Lemma \ref{lem:auxiliary-codimension-bound} and using
$|J|=r+\varepsilon$, we obtain
\[
\begin{aligned}
\mathrm{H}(A_1)
&=\mathrm{H}(A_1\mid S)\\
&\leq
\bar{\Delta}_{A_1}(J)
+(2r+\varepsilon-2)\mathrm{H}(X)
+\sum_{i\in J}\mathrm{H}(X_i)\\
&\quad+
(r+\varepsilon)\bigl(\Delta_{A_b}-\mathrm{H}(A_b)\bigr)\\
&\quad+
2\sum_{i\in K\setminus\{b\}}
\bigl(\Delta_{A_i}-\mathrm{H}(A_i)\bigr)
+\varepsilon\bigl(\Delta_{A_1}-\mathrm{H}(A_1)\bigr).
\end{aligned}
\]
Rearranging gives \eqref{eq:general-char-rank-inequality}. To show necessity, let $L=\{1\}\cup K$ and take a basis
$\{e_i:i\in L\}$ of $V=\mathbb{F}^{r+1}$. Put
$x=\sum_{i\in L}e_i$ and define
\begin{equation}
\label{eq:general-counterexample-subspaces}
\begin{aligned}
A_i&=\langle e_i\rangle,\qquad
X_i=\langle x-e_i\rangle, && i\in L,\\
A_i&=X_i=\langle0\rangle, && i\in I\setminus L,\\
X&=\langle x\rangle.
\end{aligned}
\end{equation}
The source subspaces are independent, and the encoding and decoding
relations give $\Delta_{A_i}=0$ for all $i\in I$.
In addition, $\bar{\Delta}_{A_1}(J)
=\mathrm{H}(A_1\mid X_j,\ j\in J)$. Suppose first that $\varepsilon=0$, so that $J=K$.
Comparing coordinates in $e_1=\sum_{j\in K}c_j(x-e_j)$, with $C=\sum_{j\in K}c_j$, gives $C=1$ and $c_j=C$ for every
$j\in K$. Thus this representation exists if and only if
$r-1=0$ in $\mathbb{F}$. Now suppose that $\varepsilon=1$, so that $J=L$.
Comparing coordinates in $e_1=\sum_{j\in L}c_j(x-e_j)$, with $C=\sum_{j\in L}c_j$, gives $c_1=C-1$ and $c_j=C$ for every $j\in K$.
Substitution into the definition of $C$ yields $rC=1$.
Thus this representation exists if and only if $r$ is nonzero
in $\mathbb{F}$. In either excluded characteristic,
$\bar{\Delta}_{A_1}(J)=0$, and the left- and right-hand
sides of \eqref{eq:general-char-rank-inequality} are
$3r+2\varepsilon-1$ and $3r+2\varepsilon-2$, respectively.
Hence the inequality is violated by one unit.
\end{proof}

\begin{remark}
For a fixed $J$, the pivot $b$ may be chosen arbitrarily in $K$,
yielding the corresponding relabelings of the asymmetric inequality.
When $J$ is a proper subset of $I$, the validity conditions depend
on $r=|J\setminus\{1\}|$, rather than on the total number of
source subspaces. This result concerns the dependency pattern
specified in Lemma \ref{lem:There-exist-linear 1}; it does not
assert that arbitrary network topologies admit the same construction.
\end{remark}

The following two corollaries recover the inequalities
associated with the two network families by taking
$K=I\setminus\{1\}$, $b=2$, and $r=m+1$. Under these choices,
the configuration \eqref{eq:general-counterexample-subspaces}
coincides with the subspace arrangement in
\eqref{eq:counterexample-subspaces}, now considered over an
arbitrary field $\mathbb F$.
\begin{corollary}
\label{Teorema principal}
For any $m\geq2$, let $A_i$, $X_i$, $i\leq m+2$, and $X$
be subspaces of a finite-dimensional vector space $V$ over a field
$\mathbb{F}$ such that $m$ is nonzero in $\mathbb{F}$.
The Char-$m$-network inequality is
\begin{equation}
\label{eq: Desigualdad principal no divide m}
\begin{aligned}
\mathrm{H}(A_1)
+(m+1)\mathrm{H}(A_2)
+2\sum_{i=3}^{m+2}\mathrm{H}(A_i)
&\leq 2m\,\mathrm{H}(X)
+\sum_{i=2}^{m+2}\mathrm{H}(X_i)\\
&\quad+\bar{\Delta}_{A_1}
+(m+1)\Delta_{A_2}
+2\sum_{i=3}^{m+2}\Delta_{A_i},
\end{aligned}
\end{equation}
where $\Delta_{A_i}$ and $\bar{\Delta}_{A_1}
=\bar{\Delta}_{A_1}(I\setminus\{1\})$
are as defined above. The inequality fails, in general, over
every field of positive characteristic dividing $m$.
\end{corollary}

\begin{proof}
Take $J=I\setminus\{1\}$, and hence $\varepsilon=0$, in
Theorem \ref{thm:general-char-rank-inequality}.
The counterexample \eqref{eq:counterexample-subspaces}
has left- and right-hand sides $3m+2$ and $3m+1$,
respectively, whenever $m=0$ in $\mathbb F$.
\end{proof}

\begin{corollary}
\label{prop: segunda desigualdad}
For any $m\geq1$, let $A_i$, $X_i$, $i\leq m+2$, and $X$
be subspaces of a finite-dimensional vector space $V$ over a field
$\mathbb{F}$ of positive characteristic dividing $m+1$.
The non-Char-$\left(m+1\right)$-network inequality is
\begin{equation}
\label{eq: desigualdad principal divide m+1}
\begin{aligned}
2\mathrm{H}(A_1)
+(m+2)\mathrm{H}(A_2)
+2\sum_{i=3}^{m+2}\mathrm{H}(A_i)
&\leq (2m+1)\mathrm{H}(X)
+\sum_{i=1}^{m+2}\mathrm{H}(X_i)\\
&\quad+\bar{\Delta}^{*}_{A_1}
+\Delta_{A_1}
+(m+2)\Delta_{A_2}
+2\sum_{i=3}^{m+2}\Delta_{A_i},
\end{aligned}
\end{equation}
where $\Delta_{A_i}$ and $\bar{\Delta}^{*}_{A_1}
=\bar{\Delta}_{A_1}(I)$ are as defined above.
The inequality fails, in general, over every field of characteristic
zero or positive characteristic not dividing $m+1$.
\end{corollary}

\begin{proof}
Take $J=I$, and hence $\varepsilon=1$, in
Theorem \ref{thm:general-char-rank-inequality}.
The counterexample \eqref{eq:counterexample-subspaces}
has left- and right-hand sides $3m+4$ and $3m+3$,
respectively, whenever $m+1$ is nonzero in $\mathbb F$.
\end{proof}

\begin{corollary}
For every integer \(N\geq7\), the two families of inequalities
obtained in this work provide a characteristic-dependent linear
rank inequality involving exactly \(N\) subspaces.
\end{corollary}

\begin{proof}
For even \(N\), take \(m=(N-4)/2\) in the
Char-\(m\)-network inequality. It involves exactly \(2m+4=N\)
subspaces. For odd \(N\), take \(m=(N-5)/2\) in the
non-Char-\((m+1)\)-network inequality, which involves exactly
\(2m+5=N\) subspaces.
\end{proof}

\section{Comparison of inequalities}

Having obtained characteristic-dependent linear rank inequalities
from both network families, we now examine some of their
consequences. We first illustrate the inequalities in the simplest
relevant cases, obtained by setting $m=2$ in Corollaries
\ref{Teorema principal} and \ref{prop: segunda desigualdad}.
We do not expand the $m=1$ instance of Corollary
\ref{prop: segunda desigualdad}, since it implies, after
relabeling, the non-Fano-network inequality
\eqref{eq:nonfano-inequality} obtained in \cite{ref11}.
Indeed, identify $(A_1,A_2,A_3,X_1,X_2,X_3,X)$ in our
$m=1$ instance with $(A_3,A_2,A_1,A_6,A_5,A_4,A_7)$
in \eqref{eq:nonfano-inequality}. The latter is then
obtained by adding $\mathrm H(A_3\mid A_6,A_7)$ to
the right-hand side.
We then compare the Char-$2$-network inequality with the
Fano-network inequality \eqref{eq:fano-inequality}, also obtained
in \cite{ref11}, to investigate whether either inequality is
implied by the other together with the Shannon-type inequalities.
Finally, we establish a general relationship between the
Char-$m$-network and non-Char-$(m+1)$-network inequalities
for every $m\geq2$.

\begin{example}
Let $A_{1}$, $A_{2}$, $A_{3}$, $A_{4}$, $X_{1}$, $X_{2}$, $X_{3}$,
$X_{4}$, and $X$ be subspaces of a finite-dimensional vector space
$V$ over a field $\mathbb{F}$. We obtain the following inequalities for the Char-$2$ and non-Char-$3$ networks.

\medskip

If the characteristic of $\mathbb{F}$ is different from $2$, then
\begin{equation}
\label{eq:char2-network-inequality}
\begin{aligned}
\mathrm{H}(A_1)
+3\mathrm{H}(A_2)
+2\mathrm{H}(A_3)
+2\mathrm{H}(A_4)
&\leq
4\mathrm{H}(X)
+\mathrm{H}(X_2)
+\mathrm{H}(X_3)
+\mathrm{H}(X_4)
\\
&\quad
+\mathrm{H}(A_1\mid X_2,X_3,X_4)
+3\mathrm{H}(A_2\mid X_2,X)
\\
&\quad
+2\mathrm{H}(A_3\mid X_3,X)
+2\mathrm{H}(A_4\mid X_4,X)
\\
&\quad
+4\mathrm{H}(X_2\mid A_1,A_3,A_4)
+3\mathrm{H}(X_3\mid A_1,A_2,A_4)
\\
&\quad
+3\mathrm{H}(X_4\mid A_1,A_2,A_3)
+7\mathrm{H}(X\mid A_1,A_2,A_3,A_4)
\\
&\quad
+8\Bigl(
\mathrm{H}(A_1)
+\mathrm{H}(A_2)
+\mathrm{H}(A_3)
+\mathrm{H}(A_4)
\\
&\hspace{2.1cm}
-\mathrm{H}(A_1,A_2,A_3,A_4)
\Bigr).
\end{aligned}
\end{equation}

\medskip

If the characteristic of $\mathbb{F}$ is $3$, then
\begin{equation}
\label{eq:nonchar3-network-inequality}
\begin{aligned}
2\mathrm{H}(A_1)
+4\mathrm{H}(A_2)
+2\mathrm{H}(A_3)
+2\mathrm{H}(A_4)
&\leq
5\mathrm{H}(X)
+\mathrm{H}(X_1)
+\mathrm{H}(X_2)
+\mathrm{H}(X_3)
+\mathrm{H}(X_4)
\\
&\quad
+\mathrm{H}(A_1\mid X_1,X_2,X_3,X_4)
+\mathrm{H}(A_1\mid X_1,X)
\\
&\quad
+4\mathrm{H}(A_2\mid X_2,X)
+2\mathrm{H}(A_3\mid X_3,X)
\\
&\quad
+2\mathrm{H}(A_4\mid X_4,X)
+2\mathrm{H}(X_1\mid A_2,A_3,A_4)
\\
&\quad
+5\mathrm{H}(X_2\mid A_1,A_3,A_4)
+3\mathrm{H}(X_3\mid A_1,A_2,A_4)
\\
&\quad
+3\mathrm{H}(X_4\mid A_1,A_2,A_3)
+9\mathrm{H}(X\mid A_1,A_2,A_3,A_4)
\\
&\quad
+10\Bigl(
\mathrm{H}(A_1)
+\mathrm{H}(A_2)
+\mathrm{H}(A_3)
+\mathrm{H}(A_4)
\\
&\hspace{2.1cm}
-\mathrm{H}(A_1,A_2,A_3,A_4)
\Bigr).
\end{aligned}
\end{equation}

\end{example}

We compare the Char-$2$-network inequality
\eqref{eq:char2-network-inequality} with the Fano-network inequality
\eqref{eq:fano-inequality}, obtained in \cite{ref11}. We first record
a low-dimensional property of the general inequality that will be useful in this comparison.

\begin{theorem}
\label{prop:char2-dimension-three}
With the notation of Theorem
\ref{thm:general-char-rank-inequality}, inequality
\eqref{eq:general-char-rank-inequality} holds over
fields of every characteristic whenever $\dim V\leq r$.
\end{theorem}

\begin{proof}
Since $\dim V\leq r$, by the chain rule we have
\[
\begin{aligned}
r
&\geq \mathrm H(A_1,A_i:i\in K)\\
&=\mathrm H(A_1)
+\sum_{i\in K}
\mathrm H(A_i\mid A_1,A_k,\ k\in K,\ k<i).
\end{aligned}
\]
Since the right-hand side consists of $r+1$ nonnegative integers, at least one of them must be zero. Consequently, there exists $j\in\{1\}\cup K$ such that
\[
A_j\leq
\sum_{i\in(\{1\}\cup K)\setminus\{j\}}A_i.
\]
Therefore,
\[
\sum_{i\in I}A_i
=
\sum_{i\in I\setminus\{j\}}A_i.
\]
Thus, in the construction of Lemma
\ref{lem:There-exist-linear 1}, we may apply Lemma
\ref{lema 3 MFI} to define the functions $f^i$,
$i\in I\setminus\{j\}$, and set $f^j=0$ without
changing the codimension bounds. Let $s\in S$. By Lemma
\ref{lem:If-the-characteristic S nulo 1}, there exists $u\in\bigcap_{i\in K}\tilde A_i$ such that $s=-rf^1(u)$. If $j=1$, then $f^1=0$, and hence $s=0$.
If $j\in K$, since $f^jg_j=1$ on $\bar A_j$
and $f^j=0$, we obtain $\bar A_j=\langle0\rangle$. Consequently, $\tilde A_j=\langle0\rangle$,
which implies $u=0$ and hence $s=0$. Therefore, $S=\langle0\rangle$, independently of
the characteristic of $\mathbb F$. The result follows
from Lemma \ref{lem:auxiliary-codimension-bound}, as in the proof of Theorem
\ref{thm:general-char-rank-inequality}.
\end{proof}

\begin{remark}
The preceding theorem, together with the
counterexample in Theorem
\ref{thm:general-char-rank-inequality}, establishes
that, for each characteristic in which inequality
\eqref{eq:general-char-rank-inequality} fails in general,
the minimum dimension of an ambient vector space
admitting a counterexample is exactly $r+1$.
In particular, for both the Char-$m$ and
non-Char-$(m+1)$ network inequalities, this minimum
dimension is $m+2$ in each excluded characteristic.
\end{remark}

\begin{proposition}
\label{prop:char2-does-not-imply-fano}
The Fano-network inequality
\eqref{eq:fano-inequality} is not implied by the Char-$2$-network
inequality \eqref{eq:char2-network-inequality} together with the
Shannon-type inequalities.
\end{proposition}

\begin{proof}
Dougherty, Freiling, and Zeger showed in \cite{ref11} that the
Fano-network inequality \eqref{eq:fano-inequality} is valid over every
field whenever $\dim V\leq 2$, but may fail over fields of
characteristic $2$ when $\dim V=3$. Consider the scalar-linear solution of the Fano network over
$\mathbb{F}_2$ represented in Figure \ref{fig:Left:-Fano-network}(c). Under the identification \eqref{eq:fano-variable-identification}, this configuration violates the Fano-network inequality
\eqref{eq:fano-inequality}. On the other hand, its ambient space has dimension $3$. Hence, by
Theorem \ref{prop:char2-dimension-three}, the Char-$2$-network
inequality \eqref{eq:char2-network-inequality} is satisfied for every
choice of its variables as subspaces of this ambient space. All
Shannon-type inequalities are also satisfied. Therefore, the
Fano-network inequality is not implied by the Char-$2$-network
inequality together with the Shannon-type inequalities.
\end{proof}

\begin{remark}
\label{rem:fano-converse-computation}
We also investigated the converse non-implication within a specified
class of variable substitutions. Consider the subspaces defined in
\eqref{eq:counterexample-subspaces} for $m=2$ over $\mathbb{F}_2$,
which form a counterexample to the Char-$2$-network inequality
\eqref{eq:char2-network-inequality}. In this case, the relevant
subspaces are $A_1$, $A_2$, $A_3$, $A_4$, $X_2$, $X_3$, $X_4$, $X$, with $X_1$ omitted. For this configuration, the left- and right-hand
sides of \eqref{eq:char2-network-inequality} are $8$ and $7$,
respectively, so the inequality is violated. We evaluated the Fano-network inequality
\eqref{eq:fano-inequality} under every assignment of its seven
variables to these eight subspaces, allowing repetitions. There are
$8^7=2\,097\,152$ such assignments, and
\eqref{eq:fano-inequality} is satisfied in every case. Since the rank
function associated with this configuration also satisfies all
Shannon-type inequalities, it follows that
\eqref{eq:char2-network-inequality} cannot be obtained as a
nonnegative linear combination of the Shannon-type inequalities and
these $8^7$ instances of the Fano-network inequality. Thus, the converse non-implication is established for direct
substitutions among the eight specified subspaces, allowing
repetitions, but not for more general substitutions.
\end{remark}

\begin{theorem}
\label{prop:general-specialization}
With the notation of Theorem
\ref{thm:general-char-rank-inequality}, consider the two
instances of inequality \eqref{eq:general-char-rank-inequality}
obtained by taking $J=K$ and $J=\{1\}\cup K$, respectively,
with the same pivot $b\in K$. If either
$X_1\leq X$ or $X_1\leq\sum_{i\in K}X_i$, then the former inequality, together with the Shannon-type
inequalities, implies the latter. Consequently, under either
of these conditions, the latter inequality holds for all
subspace arrangements over $\mathbb F$ in ambient spaces of
arbitrary finite dimension if and only if $r-1$ is nonzero
in $\mathbb F$.
\end{theorem}

\begin{proof}
Let $L$ and $R$ denote the differences between the
right-hand and left-hand sides of
\eqref{eq:general-char-rank-inequality} for $J=K$ and
$J=\{1\}\cup K$, respectively. Moreover, let $R_0$
denote the value of $R$ obtained by setting
$X_1=\langle0\rangle$. Since $L$ does not depend on $X_1$, a direct calculation gives
\[
\begin{aligned}
R_0-L
={}&
\mathrm H(X\mid A_1)
+\mathrm H(A_b\mid X_b,X)+\mathrm H(X_b\mid A_i,\ i\in I\setminus\{b\})
-\mathrm H(A_b)\\
&+2\mathrm H(X\mid A_i,\ i\in I)+2\left(
\sum_{i\in I}\mathrm H(A_i)
-\mathrm H(A_i:i\in I)
\right).
\end{aligned}
\]
Using Shannon-type information inequalities, we have
\[
\begin{aligned}
\mathrm H(A_b)
={}&
\mathrm I(A_b;A_i,\ i\in I\setminus\{b\})+\mathrm H(A_b\mid A_i,\ i\in I\setminus\{b\})\\
\leq{}&
\sum_{i\in I}\mathrm H(A_i)
-\mathrm H(A_i:i\in I)+\mathrm H(X_b,X\mid A_i,\ i\in I\setminus\{b\})+\mathrm H(A_b\mid X_b,X,A_i,\ i\in I\setminus\{b\})\\
\leq{}&
\sum_{i\in I}\mathrm H(A_i)
-\mathrm H(A_i:i\in I)+\mathrm H(X_b\mid A_i,\ i\in I\setminus\{b\})+\mathrm H(X\mid A_1)
+\mathrm H(A_b\mid X_b,X),
\end{aligned}
\]
where the last inequality follows from the chain rule,
monotonicity under conditioning, and the fact that $b\neq1$.
Consequently,
\[
R_0-L
\geq
2\mathrm H(X\mid A_i,\ i\in I)
+\sum_{i\in I}\mathrm H(A_i)
-\mathrm H(A_i:i\in I)
\geq0.
\]
On the other hand, a direct calculation gives
\[
\begin{aligned}
R-R_0
={}&
\mathrm H(X_1)
+2\mathrm H(X_1\mid A_i,\ i\in I\setminus\{1\})-\mathrm I(A_1;X_1\mid X_i,\ i\in K)
-\mathrm I(A_1;X_1\mid X).
\end{aligned}
\]
If $X_1\leq X$, then
$\mathrm I(A_1;X_1\mid X)=0$.
Similarly, if $X_1\leq\sum_{i\in K}X_i$, then
$\mathrm I(A_1;X_1\mid X_i,\ i\in K)=0$.
In either case, the remaining conditional mutual information
is at most $\mathrm H(X_1)$. Therefore,
\[
R-R_0\geq
2\mathrm H(X_1\mid A_i,\ i\in I\setminus\{1\})
\geq0.
\]
It follows that $R\geq R_0\geq L$, which proves the implication. By Theorem
\ref{thm:general-char-rank-inequality}, the inequality
corresponding to $J=\{1\}\cup K$ therefore holds under either
of the stated conditions whenever $r-1$ is nonzero in
$\mathbb F$. To prove necessity, consider the configuration
\eqref{eq:general-counterexample-subspaces} with
$X_1=\langle0\rangle$ over a field in which $r-1=0$.
For this configuration, $L=-1$ and $R_0-L=0$.
Since $R=R_0$, we obtain $R=-1$, showing that the
inequality fails in this characteristic.
\end{proof}
Taking $K=I\setminus\{1\}$ and $b=2$ in the preceding
theorem establishes a relationship between the Char-$m$
and non-Char-$(m+1)$ network inequalities for every $m\geq2$.
In particular, setting $X_1=\langle0\rangle$ in the latter
yields an inequality that is implied by the former together
with the Shannon-type inequalities, and whose characteristic
dependence is precisely that of the Char-$m$-network inequality.

\section{Linear coding capacity}

We now use the inequalities derived above to obtain
upper bounds on the linear coding capacities of the
associated networks. We also construct explicit linear
codes, determine their routing capacities, and compare
the resulting bounds with previously established
capacity bounds.

Consider a $(k,n)$-linear code for either family, where
$A_i$, $X_i$, $i\in I=\{1,\ldots,m+2\}$, and $X$ are
the corresponding subspaces. Then $\mathrm H(A_i)=k$,
$\mathrm H(X_i),\mathrm H(X)\leq n$. The encoding and decoding relations
make all conditional entropies in the definitions of $\Delta_{A_i}$ and
$\bar\Delta_{A_1}(J)$ vanish, with $J=I\setminus\{1\}$ for the
Char-$m$ network and $J=I$ for the non-Char-$(m+1)$ network.
Source independence gives $\sum_{i\in I}\mathrm H(A_i)-\mathrm H(A_i:i\in I)=0$.
Thus, $\Delta_{A_i}=0$ for every $i\in I$ and $\bar\Delta_{A_1}(J)=0$. For $m\geq2$ and a finite field whose characteristic does not
divide $m$, Corollary \ref{Teorema principal} yields
$(3m+2)k\leq(3m+1)n$. Hence, $\frac{k}{n}\leq\frac{3m+1}{3m+2}<1$. Consequently, the Char-$m$ network is not scalar-linearly
solvable over such fields, and its linear coding capacity
is at most $\frac{3m+1}{3m+2}$. This bound does not improve
upon the bound $\frac{2m+2}{2m+3}$ established in \cite{ref5}. Similarly, for $m\geq1$ and a finite field whose characteristic
divides $m+1$, Corollary \ref{prop: segunda desigualdad} yields
$(3m+4)k\leq(3m+3)n$. Hence, $\frac{k}{n}\leq\frac{3m+3}{3m+4}<1$. Consequently, the non-Char-$(m+1)$ network is not scalar-linearly
solvable over such fields, and its linear coding capacity
is at most $\frac{3m+3}{3m+4}$. This bound does not improve
upon the bound $\frac{2m+3}{2m+4}$ established in
\cite{ref4,ref5}.

We next construct a code achieving a uniform rate for both network
families. For the Char-$2$ network, there exists a
$(4,5)$-linear code \cite{ref22}, whose rate $\frac45$ is
$\frac{2}{35}$ below the upper bound $\frac67$ from
\cite{ref5}. We construct the following $(m+2,m+3)$-linear
code over any finite field for both the Char-$m$ network and
the non-Char-$(m+1)$ network. The subspaces are defined in
$V=\mathbb F^{(m+2)^2}$, where
$\{e_i^j:1\leq i,j\leq m+2\}$ is the canonical basis.

\[
\begin{aligned}
A_i
&=
\left\langle
e_k^i : 1\leq k\leq m+2
\right\rangle,
&&
1\leq i\leq m+2,
\\[2mm]
X_1
&=
\left\langle
\sum_{j=2}^{m+2} e_k^j
:
1\leq k\leq m+2
\right\rangle,
\\[2mm]
X_2
&=
\left\langle
\sum_{\substack{1\leq j\leq m+2\\ j\neq 2}} e_k^j
:
1\leq k\leq m+2,\;
e_2^1
\right\rangle,
\end{aligned}
\]
\[
\begin{aligned}
X_i
&=
\left\langle
\sum_{\substack{1\leq j\leq m+2\\ j\neq 2,\; j\neq i}} e_1^j,\;
\sum_{\substack{1\leq j\leq m+2\\ j\neq i}} e_k^j
:
2\leq k\leq m+2,\;
e_i^1
\right\rangle,
&&
3\leq i\leq m+2,
\\[2mm]
X
&=
\left\langle
\sum_{j=1}^{m+2} e_k^j
:
1\leq k\leq m+2,\;
e_1^2
\right\rangle.
\end{aligned}
\]
By construction, the $A_i$ are mutually independent and have
dimension $m+2$. Moreover,
$X_i\leq\sum_{j\in I\setminus\{i\}}A_j$ for every $i\in I$,
$X\leq\sum_{j\in I}A_j$, and
$\mathrm H(X_i),\mathrm H(X)\leq m+3$.
Thus, the source dimensions and encoding conditions are satisfied.
For $1\leq k\leq m+2$,
\[
e_k^1=\sum_{j=1}^{m+2}e_k^j-\sum_{j=2}^{m+2}e_k^j\in X+X_1, \qquad e_k^2=\sum_{j=1}^{m+2}e_k^j-\sum_{\substack{1\leq j\leq m+2\\j\neq2}}e_k^j\in X+X_2.
\]
Hence $A_1\leq X_1+X$ and $A_2\leq X_2+X$. For $3\leq i\leq m+2$ and $2\leq k\leq m+2$,
\[
e_k^i=\sum_{j=1}^{m+2}e_k^j-\sum_{\substack{1\leq j\leq m+2\\j\neq i}}e_k^j\in X+X_i, \qquad e_1^i=\sum_{j=1}^{m+2}e_1^j-e_1^2-\sum_{\substack{1\leq j\leq m+2\\j\neq2,\,j\neq i}}e_1^j\in X+X_i.
\]
Therefore, $A_i\leq X_i+X$ for every $3\leq i\leq m+2$. For the last receiver, we have
\[
e_1^1=(1-m)
\sum_{\substack{1\leq j\leq m+2\\j\neq2}}e_1^j
+\sum_{i=3}^{m+2}
\sum_{\substack{1\leq j\leq m+2\\j\neq2,\;j\neq i}}
e_1^j
\in\sum_{i=2}^{m+2}X_i.
\]
Since $e_j^1\in X_j$ for $2\leq j\leq m+2$, we obtain
$A_1\leq\sum_{i=2}^{m+2}X_i\leq\sum_{i=1}^{m+2}X_i$.
Hence, the last receiver can recover $A_1$ in both networks.

Consequently, the linear coding capacity of the Char-$m$ network
over finite fields whose characteristic does not divide $m$ lies
in the interval $\left[\frac{m+2}{m+3},\frac{2m+2}{2m+3}\right]$,
while the linear coding capacity of the non-Char-$\left(m+1\right)$
network over finite fields whose characteristic divides $m+1$ lies,
for $m\geq2$, in the interval
$\left[\frac{m+2}{m+3},\frac{2m+3}{2m+4}\right]$. For the Char-$m$ family, the gap between the uniform lower bound and the
previously known upper bound is
$\frac{m}{(2m+3)(m+3)}$, which decreases as the integer $m\geq2$ increases and tends to zero. For the non-Char-$\left(m+1\right)$ family, the corresponding
gap for $m\geq2$ is
$\frac{m+1}{(2m+4)(m+3)}$; it also decreases with $m$ and tends to
zero. The previously known upper bounds are those reported in \cite{ref4,ref5}.

For comparison with the linear coding capacities discussed above, we
now determine the routing capacity of both network families. Consider
a $(k,n)$-routing code for either the Char-$m$ or the
non-Char-$\left(m+1\right)$ network. For each $i$, the receiver demanding
$A_i$ has access to $X_i$ and $X$, while $X_i$ cannot carry symbols
from $A_i$. Hence, all $k$ symbols of each of the $m+2$ sources must
be routed through $X$, which implies $(m+2)k\leq n$. Thus, every routing code has rate at most $1/(m+2)$. This bound is
achieved by the same routing code for both families: taking $k=1$ and
$n=m+2$, let $A_i=a_i$, route $X=(a_1,a_2,\ldots,a_{m+2})$, and route $a_1$ through $X_2$, while leaving the remaining $X_i$ unused.
Each receiver demanding $A_i$ recovers $a_i$ directly from $X$, and
the additional receiver demanding $A_1$ recovers $a_1$ from $X_2$.
Therefore, the routing capacity is $\frac{1}{m+2}$ for the Char-\(m\) networks, \(m\geq2\), and for the non-Char-\((m+1)\) networks, \(m\geq1\). Moreover, the $(m+2,m+3)$-linear code constructed in this paper achieves rate $\frac{m+2}{m+3}$, which is strictly larger than the routing capacity $\frac{1}{m+2}$.

\section{Conclusion}

In this paper, we develop a unified construction within
the inverse function method that applies to both the
Char-$m$ and non-Char-$(m+1)$ network families.
This construction yields a general inequality
whose validity is completely characterized in terms of
the field characteristic and the parameters of the
construction. The inequalities associated with both
network families follow as particular instances. We also establish a sharp result concerning the minimum
ambient dimension admitting a counterexample in each
excluded characteristic. Furthermore, we establish a general implication between the
inequalities associated with the two network families under
suitable subspace containment conditions. We also show that
the Char-$2$-network inequality together with the Shannon-type
inequalities does not imply the Fano-network inequality,
and establish the converse non-implication within a specified
class of direct variable substitutions. From the network coding perspective, we apply the
resulting inequalities to obtain upper bounds on the
linear coding capacities of the associated networks,
although these bounds do not improve upon those
previously established in the literature.
We also determine their routing capacities and construct
an explicit $(m+2,m+3)$-linear code over any finite field,
whose achievable rate strictly exceeds the routing capacity of each corresponding network.

\section*{Acknowledgements}

The authors gratefully acknowledge the support provided by Fundaci\'on Universitaria Los Libertadores.

\section*{Declaration of AI-assisted programming}

ChatGPT (OpenAI) was used to assist in the implementation and debugging of the Python programs used for computational verification. The authors take full responsibility for the correctness of the programs and the reported results.

\bibliographystyle{plain}
\bibliography{Bibliography}

@article{ref1,
  author  = {Ahlswede, R. and Cai, N. and Li, S.-Y. R. and Yeung, R. W.},
  title   = {Network information flow},
  journal = {IEEE Trans. Inform. Theory},
  volume  = {46},
  pages   = {1204--1216},
  year    = {2000},
  doi     = {10.1109/18.850663}
}

@inproceedings{ref2,
  author    = {Blasiak, A. and Kleinberg, R. and Lubetzky, E.},
  title     = {Lexicographic products and the power of non-Linear Network Coding},
  booktitle = {2011 IEEE 52nd Annual Symposium on Foundations of Computer Science},
  pages     = {609--618},
  year      = {2011},
  doi       = {10.1109/FOCS.2011.39}
}

@article{ref3,
  author  = {Cannons, J. and Dougherty, R. and Freiling, C. and Zeger, K.},
  title   = {Network Routing Capacity},
  journal = {IEEE Transactions on Information Theory},
  volume  = {52},
  number  = {3},
  pages   = {777--788},
  year    = {2006},
  doi     = {10.1109/TIT.2005.864478}
}

@inproceedings{ref4,
  author    = {Connelly, J. and Zeger, K.},
  title     = {A class of non-linearly solvable networks},
  booktitle = {2016 IEEE International Symposium on Information Theory (ISIT)},
  address   = {Barcelona, Spain},
  pages     = {1964--1968},
  year      = {2016},
  doi       = {10.1109/ISIT.2016.7541642}
}

@article{ref5,
  author  = {Connelly, J. and Zeger, K.},
  title   = {Capacity and achievable rate regions for linear network coding over ring alphabets},
  journal = {IEEE Trans. Inf. Theory},
  volume  = {65},
  number  = {1},
  pages   = {220--234},
  year    = {2019},
  doi     = {10.1109/TIT.2018.2866244}
}

@misc{ref6,
  author = {Das, N. and Rai, B. K.},
  title  = {On the dependence of linear coding rates on the characteristic of the finite field},
  year   = {2017},
  note   = {Preprint at \url{https://arxiv.org/abs/1709.05970}}
}

@article{ref7,
  author  = {Dougherty, R. and Freiling, C. and Zeger, K.},
  title   = {Insufficiency of linear coding in network information flow},
  journal = {IEEE Transactions on Information Theory},
  volume  = {51},
  number  = {8},
  pages   = {2745--2759},
  year    = {2005},
  doi     = {10.1109/TIT.2005.851744}
}

@article{ref8,
  author  = {Dougherty, R. and Freiling, C. and Zeger, K.},
  title   = {Networks, matroids, and non-Shannon information inequalities},
  journal = {IEEE Trans. on Information Theory},
  volume  = {53},
  number  = {6},
  pages   = {1949--1969},
  year    = {2007},
  doi     = {10.1109/TIT.2007.896862}
}

@article{ref9,
  author  = {Dougherty, R. and Freiling, C. and Zeger, K.},
  title   = {Network Coding and Matroid Theory},
  journal = {Proceedings of the IEEE},
  volume  = {99},
  number  = {3},
  pages   = {388--405},
  year    = {2011},
  doi     = {10.1109/JPROC.2010.2095490}
}

@inproceedings{ref10,
  author    = {Dougherty, R.},
  title     = {Computations of Linear Rank Inequalities on Six Variables},
  booktitle = {IEEE International Symposium on Information Theory},
  address   = {Hawaii},
  pages     = {2819--2823},
  year      = {2014},
  doi       = {10.1109/ISIT.2014.6875388}
}

@article{ref11,
  author  = {Dougherty, R. and Freiling, C. and Zeger, K.},
  title   = {Achievable rate regions for network coding},
  journal = {IEEE Transactions on Information Theory},
  volume  = {61},
  number  = {5},
  pages   = {2488--2509},
  year    = {2015},
  doi     = {10.1109/TIT.2015.2403315}
}

@article{ref12,
  author  = {Farràs, O. and Kaced, T. and Martín, S. and Padró, C.},
  title   = {Improving the Linear Programming Technique in the Search for Lower Bounds in Secret Sharing},
  journal = {IEEE Transactions on Information Theory},
  volume  = {66},
  number  = {11},
  pages   = {7244--7261},
  year    = {2020}
}

@phdthesis{ref13,
  author = {Freiling, E. F.},
  title  = {Characteristic dependent linear rank inequalities and applications to network coding},
  school = {University of California, San Diego},
  year   = {2014}
}

@incollection{ref14,
  author    = {Ingleton, A. W.},
  title     = {Representation of Matroids},
  booktitle = {Combinatorial Mathematics and its Applications},
  pages     = {149--167},
  publisher = {Academic Press},
  year      = {1969}
}

@article{ref15,
  author  = {Jafari, A. and Khazaei, S.},
  title   = {On Abelian Secret Sharing: duality and separation},
  journal = {Journal of Cryptology},
  volume  = {34},
  number  = {4},
  pages   = {39},
  year    = {2021}
}

@article{ref16,
  author  = {Kinser, R.},
  title   = {New Inequalities for Subspace Arrangements},
  journal = {Journal of Combinatorial Theory, Series A},
  volume  = {118},
  number  = {1},
  pages   = {152--161},
  year    = {2011},
  doi     = {10.1016/j.jcta.2010.08.006}
}

@article{ref17,
  author  = {Martín, S. and Padró, C. and Yang, A.},
  title   = {Secret Sharing, Rank Inequalities, and Information Inequalities},
  journal = {IEEE Transactions on Information Theory},
  volume  = {62},
  number  = {1},
  pages   = {599--609},
  year    = {2016},
  doi     = {10.1109/TIT.2015.2502259}
}

@article{ref18,
  author  = {Mejia, C.},
  title   = {Linear Secret Sharing and the Automatic Search of Linear Rank Inequalities},
  journal = {Applied Mathematical Sciences},
  volume  = {9},
  number  = {107},
  pages   = {5305--5324},
  year    = {2015},
  doi     = {10.12988/ams.2015.57478}
}

@article{ref19,
  author  = {Pe\~na-Macias, V. and Sarria, H.},
  title   = {Characteristic-Dependent Linear Rank Inequalities in 21 variables},
  journal = {Revista de la Academia Colombiana de Ciencias Exactas, Físicas y Naturales},
  volume  = {43},
  number  = {169},
  pages   = {765--770},
  year    = {2019},
  doi     = {10.18257/raccefyn.928}
}

@article{ref20,
  author  = {Pe\~na-Macias, V. and Sarria, H.},
  title   = {Characteristic-dependent linear rank inequalities via complementary vector spaces},
  journal = {Journal of Information and Optimization Sciences},
  volume  = {42},
  number  = {2},
  pages   = {345--369},
  year    = {2020},
  doi     = {10.1080/02522667.2019.1668157}
}

@article{ref21,
  author  = {Pe\~na-Macias, V.},
  title   = {Access structures for finding characteristic-dependent linear rank inequalities},
  journal = {Kybernetika - International Journal of Institute of Information Theory and Automation},
  volume  = {59},
  number  = {2},
  pages   = {198--208},
  year    = {2023},
  doi     = {10.14736/kyb-2023-2-0198}
}

@article{ref22,
  author  = {Pe\~na-Macias, V.},
  title   = {Una nota acerca del método de la función inversa de codificación de redes},
  journal = {Revista de la Academia Colombiana de Ciencias Exactas, Físicas y Naturales},
  volume  = {48},
  number  = {189},
  pages   = {936--951},
  year    = {2024},
  doi     = {10.18257/raccefyn.3018}
}

@article{ref23,
  author  = {Shen, A. and Hammer, D. and Romashchenko, A. E. and Vereshchagin, N. K.},
  title   = {Inequalities for Shannon entropy and Kolmogorov complexity},
  journal = {Journal of Computer and Systems Sciences},
  volume  = {60},
  pages   = {442--464},
  year    = {2000},
  doi     = {10.1006/jcss.1999.1677}
}

\end{document}